\documentclass[11pt]{article}
\usepackage{axodraw2}
\usepackage{amsmath}
\usepackage{cite}
\allowdisplaybreaks[1]
\usepackage{amssymb}
\usepackage[
  colorlinks=true,
  linkcolor={red!50!black},
  citecolor=violet,
  urlcolor=black,
  breaklinks=true
  ]{hyperref}
\usepackage[table]{xcolor}
\usepackage{orcidlink}
\usepackage{graphicx}

\usepackage{subcaption}

\def\dd{{\rm d}}
\newcommand{\nn}{\nonumber \\}

\renewcommand{\vec}[1]{{\bf #1}}
\newcommand{\PMom}{P}
\newcommand{\pMom}{\vec{p}}
\newcommand{\QMom}{Q}
\newcommand{\rmi}[1]{{\mbox{\scriptsize #1}}}
\newcommand{\rmii}[1]{{\mbox{\tiny\rm{#1}}}}
\newcommand\MSbar{$\overline{\rm MS}$}
\newcommand{\bmu}{\bar\Lambda}
\newcommand{\LamD}{{\bmu}}
\newcommand{\LamDInput}{\LamD_{0}}
\newcommand{\Lb}{L_b}
\newcommand{\T}{\rmii{$T$}}
\newcommand{\Tc}{T_{\rm c}}
\newcommand{\Tp}{T_{\rm p}}
\newcommand{\Tstar}{T_\star}
\newcommand{\Hstar}{H_\star}
\newcommand{\Rstar}{R_\star}
\newcommand{\geff}{g_\star}
\newcommand{\SB}{S_\rmii{$B$}}
\newcommand{\Adyn}{A_\text{dyn}}
\newcommand{\Astat}{A_\text{stat}}
\newcommand{\Vol}{\mathcal{V}}
\newcommand{\phib}{\phi_b}
\newcommand{\phiF}{\phi_\rmii{F}}
\newcommand{\alphas}{\alpha_\rmi{s}}
\newcommand{\vw}{v_w}
\newcommand{\cs}{c_s}
\newcommand{\Veff}{V_{\text{eff}}}
\newcommand{\Ogw}{\Omega_\rmii{GW}}
\newcommand{\mpl}{m_\rmii{Pl}}
\newcommand{\Mpl}{M_\rmii{Pl}}
\newcommand{\mD}{m_\rmii{D}}
\renewcommand{\mp}{m_p}
\newcommand{\Tint}[1]{{\hbox{$\sum$}\!\!\!\!\!\!\!\int\,}_{\!\!\!\!\raise-0.9ex\hbox{$\scriptstyle{#1}$}}}

\def\Lwidth{1}

\def\scfc{0.7}
\def\phgt{21}
\def\pwc{21}
\def\pwcb{31.5}
\newcommand{\PIC}[4]{\;\parbox[c]{#2 pt}{\begin{picture}(#2,#3)(0,0)
\SetWidth{1.0}\SetScale{#4} #1 \end{picture}}\;}
\newcommand{\pic}[1]{\PIC{#1}{\pwc}{\phgt}{\scfc}}
\newcommand{\picb}[1]{\PIC{#1}{\pwcb}{\phgt}{\scfc}}
\def\pwcc{42}
\newcommand{\picc}[1]{\PIC{#1}{\pwcc}{\phgt}{\scfc}}
\newcommand*{\Agl}[1]{\csname Agl\romannumeral#1\endcsname}
\newcommand*{\Asr}[1]{\csname Asr\romannumeral#1\endcsname}
\def\Agli(#1,#2)(#3,#4,#5){
  \PhotonArc(#1,#2)(#3,#4,#5){\Lwidth}
  {2 pi mul #3 mul 360 div #4 #5 sub #4 #5 sub mul sqrt mul Ldensity mul 2 div}}
\def\Asri(#1,#2)(#3,#4,#5){\DashCArc(#1,#2)(#3,#4,#5){3}}
\def\Aglii(#1,#2)(#3,#4,#5){
  \DoublePhotonArc(#1,#2)(#3,#4,#5){\Lwidth}
  {2 pi mul #3 mul 360 div #4 #5 sub #4 #5 sub mul sqrt mul Ldensity mul 2 div}{1.5}}
\def\Asrii(#1,#2)(#3,#4,#5){\DashDoubleArc(#1,#2)(#3,#4,#5){1.5}{3}}
\newcommand*{\Lgl}[1]{\csname Lgl\romannumeral#1\endcsname}
\newcommand*{\Lsr}[1]{\csname Lsr\romannumeral#1\endcsname}
\def\Lgli(#1,#2)(#3,#4){\Photon(#1,#2)(#3,#4){\Lwidth}{4}}
\def\Lsri(#1,#2)(#3,#4){\DashLine(#1,#2)(#3,#4){3}}
\def\Vtxz{\picb{
  \Vertex(22.5,15){3}}}
\def\TopoVR(#1){\pic{%
  #1(15,15)(15,0,180)%
  #1(15,15)(15,180,360)%
}}
\def\TopoXmas{\PIC{%
  \CArc(15,15)(15,0,360)%
  \Line(13.600,0.065)(13.600,4.900)\Line(16.400,0.065)(16.400,4.900)%
  \SetWidth{0.7}%
  \Gluon(10.100,22.500)(15.000,30.000){0.8}{2}%
  \Gluon(15.000,30.000)(19.900,22.500){0.8}{2}%
  \Gluon(19.900,22.500)(10.100,22.500){0.8}{2}%
  \Gluon(6.746,14.000)(11.711,21.600){0.8}{2}%
  \Gluon(18.289,21.600)(23.254,14.000){0.8}{2}%
  \Gluon(23.254,14.000)(6.746,14.000){0.8}{4}%
  \Gluon(3.392,5.500)(8.358,13.100){0.8}{2}%
  \Gluon(21.642,13.100)(26.608,5.500){0.8}{2}%
  \Gluon(26.608,5.500)(3.392,5.500){0.8}{5}%
  \SetWidth{1.0}}{10.5}{10.5}{0.35}}
\def\TopoVRx(#1){\pic{%
  #1(15,15)(15,0,180)%
  #1(15,15)(15,180,360)%
  \Line(11.5,26.5)(18.5,33.5)\Line(11.5,33.5)(18.5,26.5)}}
\def\ToptVE(#1,#2){\picc{%
  #1(15,15)(15,0,360)%
  #2(45,15)(15,-180,180)}}
\def\ToptVS(#1,#2,#3){\pic{%
  #1(15,15)(15,0,180)%
  #2(15,15)(15,180,360)%
  #3(30,15)(0,15)}}
\def\TopoSB(#1,#2,#3,#4,#5,#6){\picb{%
  #1(0,15)(7.5,15)%
  #1(37.5,15)(45,15)%
  #2(22.5,15)(15,0,180)%
  #3(22.5,15)(15,180,360)%
  \Text(-2,15)[r]{$\scriptstyle #4$}%
  \Text(47,15)[l]{$\scriptstyle #4$}%
  \Text(22.5,34)[b]{$\scriptstyle #5$}%
  \Text(22.5,-4)[t]{$\scriptstyle #6$}}}
\def\SPropCircPropn(#1,#2,#3){\picb{%
  #1(0,15)(15.5,15)%
  #1(30.5,15)(45,15)%
  \GCirc(22.5,15){8}{0.75}%
  \Text(22.5,15)[c]{$\scriptstyle #3$}%
  \Text(-2,15)[r]{$\scriptstyle #2$}%
  \Text(47,15)[l]{$\scriptstyle #2$}}}
\newcommand{\txtdiag}[1]{\vcenter{\hbox{\scalebox{0.45}{#1}}}}
\def\Vtxzn{\PIC{\Vertex(4.5,15){3}}{6.3}{\phgt}{\scfc}}
\newcommand{\inl}[2]{\,\begin{picture}(#1,6)(0,-3)
\SetWidth{1.0}\SetScale{\scfc} #2 \end{picture}\,}
\newcommand{\lnV}{\inl{4.2}{\Vertex(3,0){3}}}
\newcommand{\lnS}{\inl{11.2}{\DashLine(0,0)(16,0){3}}}
\newcommand{\lnG}{\inl{11.2}{\Photon(0,0)(16,0){\Lwidth}{2}}}
\newcommand{\lnSx}{\inl{16.8}{\DashLine(0,0)(24,0){3}%
  \Line(8.5,-3.5)(15.5,3.5)\Line(8.5,3.5)(15.5,-3.5)}}
\newcommand{\lnSS}{\inl{11.2}{\DashDoubleLine(0,0)(16,0){1.5}{3}}}
\makeatletter
\def\underbracket#1_#2{%
  \mathord{\mathop{\vtop{\m@th\ialign{##\crcr
    $\hfil\displaystyle{#1}\hfil$\crcr
    \noalign{\kern2\p@\nointerlineskip}%
    \vrule\@height4\p@\@width.4\p@
    \leaders\vrule\@height.4\p@\hfill
    \vrule\@height4\p@\@width.4\p@\crcr
    \noalign{\kern2\p@}}}}\limits_{#2}}}
\makeatother
\def\ubstrut{\vphantom{V^\rmi{1loop}_\rmii{CW}}}

\makeatletter \@addtoreset{equation}{section} \makeatother
\renewcommand{\theequation}{\arabic{section}.\arabic{equation}}
\makeatletter
\renewcommand\section{\@startsection{section}{1}{\z@}%
  {-5.5ex \@plus -1ex \@minus -.2ex}%
  {2.3ex \@plus.2ex}%
  {\normalfont\large\bfseries}}
\renewcommand\subsection{\@startsection{subsection}{2}{\z@}%
  {-3.25ex\@plus -1ex \@minus -.2ex}%
  {1.5ex \@plus .2ex}%
  {\normalfont\normalsize\bfseries}}
\renewcommand{\@seccntformat}[1]{%
  \csname the#1\endcsname.\hspace{1.0em}}
\makeatother

\begin{document}

\flushbottom

\begin{titlepage}

\begin{flushright}
  December 2026\href{https://pschicho.github.io/xmas/}{\TopoXmas}
\end{flushright}
\begin{centering}

\vfill

{\Large{\bf
  On the naturalness of gravitational waves\\
  from strong first-order phase transitions
}}

\vspace{0.8cm}

\renewcommand{\thefootnote}{\fnsymbol{footnote}}
Fabio Bernardo%
\orcidlink{0009-0008-0719-3219}%
\,$^{\rm a,}$%
\footnote{fabio.bernardo@unige.ch},
Andrea Ianniccari%
\orcidlink{0009-0008-9885-7737}%
\,$^{\rm a,}$%
\footnote{andrea.ianniccari@unige.ch},
Antonio J.~Iovino%
\orcidlink{0000-0002-8531-5962}%
\,$^{\rm b,}$%
\footnote{a.iovino@nyu.edu}
and
Philipp Schicho%
\orcidlink{0000-0001-5869-7611}%
\,$^{\rm a,}$%
\footnote{philipp.schicho@unige.ch}

\vspace{0.8cm}

$^{\rm a}$%
{\em
  Department of Theoretical Physics and Gravitational Wave Science Center,\\
  24 quai E.~Ansermet, CH-1211 Geneva 4, Switzerland
}

\vspace{0.3cm}

$^{\rm b}$%
{\em
  New York University, Abu Dhabi, PO Box 129188 Saadiyat Island, Abu Dhabi, UAE
}

\vspace*{0.8cm}

\mbox{\bf Abstract}

\end{centering}

\vspace*{0.3cm}

\noindent
Strong and slow first-order phase transitions in
the early universe can produce a
stochastic gravitational-wave background within reach of
the Laser Interferometer Space Antenna (LISA).
Applying a modified version of
Wilson's naturalness criterion to the Abelian Higgs model,
we find that naturalness is
progressively lost as the transition becomes
strong enough to be observed by LISA.
Conversely,
the large sensitivity to
the model parameters that renders such a signal
unnatural implies that its detection would allow one to
determine a combination of these parameters
with high precision.
Along the way,
using an effective theory for strong transitions,
we derive
the gauge-invariant effective potential and
the nucleation rate at next-to-next-to-leading order.

\vfill
\end{titlepage}

\clearpage

\renewcommand{\thefootnote}{\arabic{footnote}}
\setcounter{footnote}{0}

\section{Introduction}
\label{sec:intro}

Cosmological first-order phase transitions offer a compelling window into the physics of
the early universe, since the gravitational waves (GWs) that they
generate~\cite{Witten:1984rs,Hogan:1986dsh,Kosowsky:1991ua,Kosowsky:1992rz,
Kamionkowski:1993fg} would provide insight into new physics beyond
the Standard Model (BSM)~\cite{Hindmarsh:2013xza,Hindmarsh:2015qta,Schwaller:2015tja,
  Hindmarsh:2017gnf,Caprini:2019egz,Caprini:2024gyk
} (see~\cite{Caprini:2015zlo,Weir:2017wfa,Caprini:2018mtu,
  Hindmarsh:2020hop,Athron:2023xlk
} for reviews).
The resulting stochastic GW background (SGWB) is among the targets of
the Laser Interferometer Space Antenna
(LISA)~\cite{LISA:2017pwj,LISACosmologyWorkingGroup:2022jok,
  Caprini:2024hue}.
Signals from stronger and slower transitions
are more likely to be detectable.
For this reason, a considerable effort has been devoted to strong and strongly
supercooled transitions~\cite{Konstandin:2011dr,Marzola:2017jzl,Marzo:2018nov,
  Ellis:2018mja,Ellis:2019oqb,Lewicki:2019gmv,Ellis:2020nnr,
  Lewicki:2020jiv,Lewicki:2020azd,Baldes:2020kam,
  Lewicki:2021xku,Baldes:2021aph,Gouttenoire:2021kjv,
  Lewicki:2022pdb},
which have also been related to the signal observed by
pulsar timing arrays (PTAs)~\cite{Gouttenoire:2023bqy} and to the formation of
primordial black holes (PBHs)~\cite{%
  Gouttenoire:2023naa,Lewicki:2023ioy,Lewicki:2024ghw,
  Franciolini:2025ztf,Gouttenoire:2026qit,Gouttenoire:2026vgf
}.
The theoretical uncertainties that
affect such predictions have been
assessed in, e.g.,~\cite{%
  Croon:2020cgk,Athron:2022mmm,Gould:2023ovu,
  Ekstedt:2024etx}.

A natural question is whether a signal within the reach of LISA is obtained
for generic values of the parameters of the underlying model,
or whether it requires a certain amount of fine-tuning.
In this work we address this question by adopting the measure of naturalness that has
recently been employed for PBH formation~\cite{Iovino:2025tcv}.

To quantify the degree of fine-tuning of a physical observable $X$,
one can consider its logarithmic derivative with respect to
any fundamental parameter $a$ on which $X$ depends~\cite{Ellis:1986yg,Barbieri:1987fn},
\begin{equation}
    c(X, a) \equiv \left| \frac{\partial\ln X}{\partial\ln a} \right|
    \,.
    \label{eq:sensitivity}
\end{equation}
In this context,
configurations with $c\gg1$ are then considered fine-tuned.
This measure was originally introduced to derive upper bounds on the masses of
the supersymmetric particles and has been widely used since then~\cite{Barbieri:1987fn,
Barbieri:1988zs,deCarlos:1993rbr,Dimopoulos:1995mi} (cf.\ also~\cite{Giudice:2008bi,
Giudice:2017pzm}).
It represents a practical realization of Wilson's concept of
naturalness~\cite{Susskind:1978ms}
(cf.\ also~\cite{tHooft:1979rat}), according to which
the observable properties of a system should be stable against
minute variations of its fundamental parameters.

However, as pointed out in~\cite{%
  deCarlos:1993rbr,Anderson:1994dz,Anderson:1994tr,
  Anderson:1996ew},
the bare sensitivity $c$ does not by itself constitute
a measure of fine-tuning or naturalness.
Although physical quantities depend sensitively on minute variations
of the fundamental parameters when there is fine-tuning,
the latter is not necessarily implied by the condition $c\gg1$.
In other words, eq.~\eqref{eq:sensitivity} is a measure of \textit{sensitivity}, and
sensitivity does not automatically translate into fine-tuning.
To illustrate this concept, let us consider the example
of the proton mass $\mp$~\cite{Anderson:1994dz}, which depends sensitively
on small variations of the strong coupling constant at high energies,
\begin{equation}
    \alphas(\LamD) = \frac{\alphas(\mpl)}{1-\beta_0\,\alphas(\mpl)\ln(\mpl/\LamD)}
    \,,
\end{equation}
where $\LamD$ is the renormalization scale,
$\mpl=1.221\times10^{19}\,\mathrm{GeV}$ is
the Planck mass, and
$\beta_0$ is the one-loop coefficient of the QCD beta function.
Defining the proton mass through the condition $\alphas(\LamD=\mp)=1$,
we obtain
\begin{equation}
    c(\mp, \alphas(\mpl)) \simeq \frac{1}{\beta_0} \frac{1}{\alphas(\mpl)}
    \simeq 10^2
    \,.
\end{equation}
The large value of $c(\mp,\alphas(\mpl))$ reflects
the extreme sensitivity of the proton
mass to variations of $\alphas(\mpl)$.
This sensitivity would, however, be present independently of the numerical
value of the proton mass, and therefore it is inappropriate to interpret a mass of
$\mathcal{O}(1~\mathrm{GeV})$ as evidence of fine-tuning.
Indeed, the lightness of the proton is a direct consequence of asymptotic freedom
and of the logarithmic running of the QCD gauge coupling,
and therefore it poses no naturalness problem.
Closely related issues were encountered in the early discussions of naturalness in
supersymmetric models, where the pronounced dependence of the superpartner masses on the
top-quark mass~\cite{Barbieri:1988zs} artificially enhanced the estimates of fine-tuning
by roughly one order of magnitude.
See also~\cite{deCarlos:1993rbr} for
the limitations of the ordinary criterion.

Another example is provided by
the single-field inflationary models producing PBHs
through an enhancement of the curvature power spectrum at small scales,
which are commonly regarded as fine-tuned because of the large sensitivity
to the parameters governing the ultra-slow-roll (USR) phase~\cite{Cole:2023wyx}.
To see this explicitly, consider for simplicity a Gaussian distribution for the density
contrast, for which the PBH mass fraction reads
\begin{equation}
    \beta_\rmii{PBH} \sim \exp\!\left(-\frac{\delta_{\rm c}^2}{2\mathcal{A}}\right)
    \,,
\end{equation}
where $\delta_{\rm c} \simeq 0.5$ is the threshold for
collapse~\cite{Carr:1975qj,Musco:2018rwt,Escriva:2019phb,Musco:2020jjb}
and $\mathcal{A}$ is the variance of the density contrast.
The sensitivity with respect to $\mathcal{A}$ then evaluates to
\begin{equation}
    c(\beta_\rmii{PBH}, \mathcal{A}) = \frac{\delta_{\rm c}^2}{2\mathcal{A}}
    \simeq\ln\frac{1}{\beta_\rmii{PBH}}
    \,,
\end{equation}
which is much larger than unity for CMB-scale amplitudes $\mathcal{A} \sim 10^{-9}$,
precisely where the PBH abundance is totally negligible
and the model is cosmologically harmless, and decreases for the larger amplitudes
at which the PBH abundance becomes relevant~\cite{Carr:2020gox}.
The measure~\eqref{eq:sensitivity} thus assigns the largest fine-tuning
to the most innocuous regions of parameter space, and therefore it cannot be regarded
as a reliable indicator of naturalness.

A reliable measure of fine-tuning must therefore compare the sensitivity $c$
of a particular choice of parameters with a measure of its average value $\bar{c}$
over the parameter space.
Following~\cite{Anderson:1994dz,Anderson:1994tr,Anderson:1995cp,Anderson:1996ew}, we
adopt the ratio
\begin{align}
    \gamma &\equiv \frac{c}{\bar{c}}
    \,, &
    \bar{c} &\equiv \frac{\int \dd a\, c(X,a)}{\int \dd a}
    \,,
    \label{eq:gamma}
\end{align}
where the integrals extend over the range of the parameters under consideration.
This definition implements a modified version of Wilson's naturalness
criterion~\cite{Susskind:1978ms}, according to which the observable properties of a
system should not be \textit{unusually} unstable under small variations of the
fundamental parameters, where ``unusually'' is defined relative to the average behavior
over the parameter space.
As a consequence, an ideally natural model satisfies $\gamma \simeq 1$, whereas strongly
fine-tuned models correspond to $\gamma \gg 1$.

At this stage, a few comments are in order:
\begin{itemize}
\item[(i)]
  The parameter $c$ quantifies sensitivity, namely how much a given physical
  observable changes under a small variation of an underlying parameter, which does not
  necessarily have a direct physical interpretation.
  From a geometric perspective, in a multi-dimensional parameter space, a
  displacement in a given direction corresponds to a variation of the model parameters,
  and $c$ measures how much the observable changes for a displacement of fixed size.
  In this sense, $c$ characterizes the local sensitivity along a given direction.
\item[(ii)]
  The parameter $\gamma$ involves by construction a normalization with respect
  to an average, and it captures how the sensitivity along a given direction compares
  with its typical value across the parameter space.
  A value $\gamma \sim \mathcal{O}(1)$ indicates that all directions in parameter space
  are equivalent, i.e., there is no preferred direction.
  Conversely, $\gamma \gg 1$ along a given direction signals that certain variations
  of the parameters are significantly more effective than others,
  while $\gamma \ll 1$ signals that they are significantly less effective.
  This can be interpreted as a lack of naturalness, since
  {\em a priori} equivalent directions
  in parameter space do not lead to comparable physical effects.
  
\item[(iii)]
  The measure $\gamma$ is a conditional naturalness criterion,
  since it answers whether, given a specified physical regime
  for the observable $X$,
  the parameter space exhibits a preferred direction.
  The range of integration that enters the average $\bar{c}$ is therefore
  the specification of the physical question that is being asked,
  and different ranges address different questions~\cite{Iovino:2025tcv}.
  In sec.~\ref{sec:res},
  the question is how natural
  the transitions with strength
  $10^{-2}<\alpha<0.5$ are, and
  we compute $\bar{c}$ as the average over all the points of
  our scan that give a transition in this range.
\end{itemize}

This criterion has been applied to a representative set
of single-field USR inflationary models of PBH production~\cite{Iovino:2025tcv},
where it has been found that the naturalness parameter satisfies $\gamma \simeq 1$
throughout the entire phenomenologically relevant range of PBH abundances.
This result holds independently of which parameter is varied and of which observable,
the power spectrum amplitude $\mathcal{A}$ or the PBH abundance $f_\rmii{PBH}$, is used
to define the sensitivity.
PBH production in single-field inflationary models is therefore not technically
unnatural.
The fine-tuning and the parameter sensitivity of related cosmological scenarios have
subsequently been investigated~\cite{Profumo:2026dek,Aljazaeri:2026tji,
Gangopadhyay:2026mck,DelGrosso:2026bkp}, including
the case of
PBHs produced by supercooled first-order phase
transitions~\cite{Profumo:2026dek,Aljazaeri:2026tji}.

Motivated by these results, in this work we apply the same criterion to the GW signal
produced by a first-order phase transition.
The sensitivity~\eqref{eq:sensitivity} of $\beta/H$ has been used to argue that slow
transitions, with $\beta/H\lesssim10$, require
a large fine-tuning~\cite{Craig:2020jfv,Kierkla:2025vwp},
and random scans of a dark sector with a spontaneously broken $\mathrm{U}(1)$ gauge
symmetry show that only a small fraction of the points with a first-order transition
produces a signal observable by
LISA~\cite{Bringmann:2023iuz} or
PTAs~\cite{Bringmann:2026xcx}.

As a concrete benchmark we consider the Abelian Higgs model at finite temperature.
This model, also known as scalar electrodynamics or $\mathrm{U}(1)$-Higgs
theory~\cite{Weinberg:1992ds,Metaxas:1995ab,Garny:2012cg},
is the simplest gauge-Higgs
theory that exhibits
a radiatively induced first-order phase transition.
The model captures the essential dynamics
of more elaborate electroweak-like scenarios, such as
a hierarchy of thermally generated scales and
radiative barrier formation through gauge boson loops.
Hence, the model provides an
ideal setup for studying both
the thermodynamics of cosmological phase transitions and
their sourced GW signals.
Indeed, this model%
\footnote{%
  The Abelian Higgs model is closely related to
  the Ginzburg--Landau theory~\cite{Kajantie:1997vc,Herbut:1996ut},
  which serves as a mean-field description
  for superconductivity, while its topological excitations
  (vortices)~\cite{%
    Kajantie:1998bg,Kajantie:1998zn,Kajantie:1999ih}
  provide a useful
  setting for studying cosmic strings~\cite{Hindmarsh:1994re,Hindmarsh:2017qff}.
  More recently, the classically conformal version of the model has been employed to
  predict PBHs from supercooled cosmological phase
  transitions~\cite{%
    Lewicki:2024sfw,Kierkla:2025vwp}.
}
provides
a simple framework for
generating an SGWB
possibly detectable by 
PTAs~\cite{Han:2023olf,Bringmann:2026xcx,Biondini:2026uds} or
next-generation space-based interferometers~\cite{%
  Jaeckel:2016jlh,Caprini:2019egz,Bernardo:2025vkz}.
We show that the naturalness parameter $\gamma$ grows progressively as the transition
becomes strong enough to be observed by LISA.

This manuscript is organized as follows.
In sec.~\ref{sec:model},
we introduce the Abelian Higgs model at finite temperature,
describe the computation of the effective potential in the EFT for strong transitions,
and summarize how the phase-transition parameters $\alpha$ and $\beta/H$
and the resulting GW spectrum are obtained.
In sec.~\ref{sec:res},
we scan the parameter space $(g_0^2,\lambda_0)$,
evaluate the sensitivity $c$ and
the naturalness parameter $\gamma$
of the phase-transition thermal parameters
$\alpha$ and $\beta/H$, and
relate them to the region detectable by LISA.
We conclude in sec.~\ref{sec:conclusions}.
Throughout this work,
we adopt natural units, in which the speed of light,
the reduced Planck constant, and
the Boltzmann constant are set to unity,
and we express masses and temperatures in GeV.

\section{The Abelian Higgs model as a benchmark}
\label{sec:model}
The four-dimensional Euclidean Lagrangian density of the model is
\begin{align}
\label{eq:Lag4d}
  \mathcal{L} =
  \frac{1}{4} F_{\mu\nu} F_{\mu\nu}
  + (D_\mu \Phi)^\dagger (D_\mu \Phi)
  + \mu^2 \Phi^\dagger \Phi
  + \lambda \bigl(\Phi^\dagger \Phi\bigr)^2
  \,,
\end{align}
where $B_\mu$ is a U(1) gauge field with gauge coupling $g$, and $\Phi$ is a complex
scalar with charge $Y_\Phi = 1$.
The covariant derivative and field-strength tensor
are $D_\mu \Phi = \partial_\mu \Phi - i g B_\mu \Phi$
and $F_{\mu\nu} = \partial_\mu B_\nu - \partial_\nu B_\mu$, respectively.
Decomposing the complex field into
a background $\phi$ and
propagating mass eigenstates $h$, $\chi$,
\begin{align}
  \Phi = \frac{1}{\sqrt{2}} \bigl(\phi + h + i \chi \bigr)
  \,,
\end{align}
the field-dependent tree-level masses read
\begin{align}
  m_\rmii{$B$}^2 &= g^2 \phi^2
  \,, &
  m_h^2 &= \mu^2 + 3\lambda \phi^2
  \,, &
  m_\chi^2 &= \mu^2 + \lambda \phi^2
  \,.
  \label{eq:masses:tree}
\end{align}
The model depends on three parameters, namely
the mass parameter $\mu^2$,
the gauge coupling $g$, and
the quartic self-coupling $\lambda$.

In sec.~\ref{sec:res},
we fix $\mu^2$ by requiring the transition to percolate at a given
temperature, so that
the strength of
the transition is mainly controlled by the ratio
$\lambda/g^4$ evaluated at the thermal scale~\cite{Gould:2026rqz}.
We use Landau gauge for our computation.
Using the imaginary-time formalism, in which the time direction is compactified on a
circle of circumference $1/T$, the fields of eq.~\eqref{eq:Lag4d}, which are all
bosonic, have a discrete spectrum of Matsubara frequencies
$p_n=2n\pi T$~\cite{Matsubara:1955ws}.
The thermodynamics of the model is governed by the free-energy density, which is
computed as the effective potential evaluated at its global minimum.

\subsection{The effective action for strong transitions}
\label{sec:EFT:strong}

At high temperature the effective potential is
usually computed within
a dimensionally reduced effective field theory
(EFT)~\cite{Kajantie:1995dw,Braaten:1995cm,Gould:2023ovu,Ekstedt:2024etx}.
However, it has been shown~\cite{Bernardo:2025vkz,Chala:2024xll} that, for very
strong transitions in the radiation-dominated regime, these EFTs are no longer
reliable.
EFTs
adapted to strong transitions have been constructed only recently~\cite{Lofgren:2023sep,
Gould:2026rqz}.
In these theories
the field that undergoes the transition,
which is also its order parameter,
remains light at the transition, while the fields that induce the transition can be
integrated out, which yields
a non-polynomial dependence of
the effective potential on
the light field~\cite{Lofgren:2023sep}.

In the Abelian Higgs model,
we integrate out the vector boson $B$,
with the broken-phase mass
$m_\rmii{$B$}\sim\pi T$,
together with the hard modes of the scalars,
for which we can expand in
the small masses $m_h^2$ and $m_\chi^2$.
The resulting EFT of
the light transitioning field $\phi$
is described
by the tree-level and one-loop actions
\begin{align}
  \label{eq:Veff:EFT}
  S_3^\rmi{tree} &=
  \int_{\vec{x}}\biggl[
    \frac{Z(\phi)}{2}(\partial_i\phi)^2
  + \underbracket{
      \Vtxz
      \TopoVR(\Agl1)
    }_{\ubstrut V_\rmii{LO}}
  + \underbracket{
      \TopoVRx(\Asr1)
      \ToptVE(\Agl1,\Asr1)
      \ToptVS(\Agl1,\Agl1,\Lsr1)
      \ToptVS(\Asr1,\Asr1,\Lgl1)
    }_{\ubstrut V_\rmii{NLO}}
  + \dots
  \biggr]
  \,, \\
  \label{eq:Veff:EFT:1loop}
  S_3^\rmi{1loop} &=
  \int_{\vec{x}}\biggl[
    \underbracket{
      \TopoVR(\Asr2)
    }_{\ubstrut V_\rmii{N$^2$LO}}
  + \dots
  \biggr]
  \,,
\end{align}
with
$Z(\phi) = 1 + Z_\rmii{NLO}(\phi) + \dots$
the scalar field renormalization.
The isolated vertex (\lnV) stands for the tree-level potential, dashed lines (\lnS) for
$h$ and $\chi$, and wavy lines (\lnG) for $B$.
Single scalar lines are massless and carry the mass insertions $m_h^2$
or $m_\chi^2$ (\lnSx), while double lines (\lnSS) are the zero Matsubara modes of $h$
and $\chi$, with the resummed masses
\begin{align}
  \widetilde{m}_\chi^2 &= \frac{V_\rmii{LO}'}{\phi}
    = \mu^2+\lambda\phi^2+(D-1)g^2\mathcal{I}_1(m_\rmii{$B$})
  \,,\nn[1mm]
  \widetilde{m}_h^2 &= V_\rmii{LO}''
    = \widetilde{m}_\chi^2+2\lambda\phi^2-2(D-1)g^4\phi^2\mathcal{I}_2(m_\rmii{$B$})
  \,,
  \label{eq:EFT:masses}
\end{align}
where $D=4-2\epsilon$,
the master integrals
$\mathcal{I}_s$ are defined in
eq.~\eqref{eq:masters}, and
counterterms are not displayed.
The LO contains the tree-level potential and the one-loop contribution of $B$ with
all its Matsubara modes, which are of the same order, as in radiative symmetry breaking
at zero temperature~\cite{Coleman:1973jx}.
The NLO contains the scalar loops with one mass insertion,
the two-loop diagrams with
at least one vector line, and
the field normalization $Z_\rmii{NLO}$ generated by
the $B$-loops~\cite{Lofgren:2021ogg,Hirvonen:2021zej}.
Since the Debye mass
of $B_0$ is $\mD^2=g^2T^2/3$ and
$\mD^{2} \ll m_\rmii{$B$}^2$
at the broken minimum,
Debye screening is
not resummed in the potential and enters order by order.
Finally, the zero modes of the light scalars
$h$ and $\chi$
enter through the loops of the EFT,
as in the one-loop action~\eqref{eq:Veff:EFT:1loop}.

In this work,
we use the EFT at N$^2$LO,%
\footnote{%
  The one-loop potential with
  daisy resummation reads
  $\Veff^\text{daisy}=V_\text{tree}+V^\text{1loop}_\text{CW}+V_\T+V_\text{daisy}$, with
  ${V_\text{tree}=\txtdiag{\Vtxzn}}$,
  ${V^\text{1loop}_\text{CW}+V_\T=\txtdiag{\TopoVR(\Asr1)}\txtdiag{\TopoVR(\Agl1)}}$ and
  ${V_\text{daisy}=\txtdiag{\TopoVR(\Asr2)}\txtdiag{\TopoVR(\Agl2)}}$,
  where double lines are daisy resummed~\cite{Arnold:1992rz}.
}
in which the effective potential is
$\Veff=V_\rmii{LO}+V_\rmii{NLO}+V_\rmii{N$^2$LO}$.
The nucleation rate per unit volume is
\begin{equation}
  \label{eq:Gamma}
  \Gamma(T)=\Adyn\Astat\,e^{-\SB(T)}
  \,,
\end{equation}
where $\SB(T)=S_3(T)/T$, with
$S_3$
the action at NLO,
evaluated on the $O(3)$-symmetric bounce of
the background field $\phi$ in
the potential
$V_\rmii{LO}(\phi,T)$~\cite{Coleman:1977py,Linde:1981zj}
(cf.\ eq.~\eqref{eq:rate}).
The dynamical prefactor $\Adyn$ is the real-time flux of configurations across
the saddle point~\cite{Langer:1969bc,Hanggi:1990zz,Berera:2019uyp}.
In the no-damping approximation~\cite{Affleck:1980ac,Ekstedt:2023sqc},
$\Adyn=\sqrt{|\lambda_-|}/(2\pi)$, with
$\lambda_-$
the negative eigenvalue of
the scalar fluctuation operator.%
\footnote{%
  With a damping coefficient $\eta$ of the unstable mode,
  $\Adyn=\bigl[(|\lambda_-|+\eta^2/4)^{1/2}-\eta/2\bigr]/(2\pi)$~\cite{%
    Hanggi:1990zz,Berera:2019uyp}.
}
The statistical prefactor $\Astat$
contains the one-loop determinants of
the fluctuations of $h$
(cf.\ eq.~\eqref{eq:Veff:EFT:1loop})
and of the zero modes of $B$, together with $\chi$ and the
ghosts,
around the bounce, as detailed in appendix~\ref{app:NLO}.

After determining the LO bounce solution,
we evaluate the NLO action on it~\cite{%
  Gould:2021ccf,Hirvonen:2022jba,Lofgren:2021ogg}.
In the tail of the bubble,
$m_\rmii{$B$}(\phi)$ becomes small, and
the gradient expansion fails for
the zero Matsubara modes of $B$~\cite{Kierkla:2025qyz}.
We therefore include their one-loop determinant in
the background of the bounce in $\Astat$, with
the Debye mass of $B_0$ as detailed
in appendix~\ref{app:NLO}.
We compute the determinants in $\Astat$ in partial waves with
the Gel'fand--Yaglom (Forman) theorem~\cite{%
  Gelfand:1959nq,Forman:1987gha,Dunne:2006ct,Baratella:2025dum}.
For other recent implementations of
the fluctuation determinants in
the Abelian Higgs model,
see~\cite{Kierkla:2025vwp,Bernardo:2026tki}.

The energy density of the symmetric phase consists of the plasma and the vacuum energy
\begin{align}
  \Delta V_0 &= \Veff(0,0)-\Veff(\phi_\rmi{min}(0),0)
  \,,
  \label{eq:DV0}
\end{align}
where $\phi_\rmi{min}(T)$ is the location of the broken minimum of $\Veff(\phi,T)$.
At $T=0$, it is the global minimum,
which we evaluate at
one loop with the couplings at $\LamD=\pi\Tp$.
Here,
$\Tp$ is the percolation temperature.

The corresponding Hubble rate is
\begin{align}
\label{eq:Hubble}
  H^2(T) &=
    \frac{\rho_\rmi{rad}(T){}+\Delta V_0}{3\Mpl^2}
  \,, &
  \rho_\rmi{rad}(T) &=
    \frac{\pi^2}{30}\,\geff T^4
  \,,
\end{align}
where
$\Mpl=\mpl/\sqrt{8\pi}$
is the reduced Planck mass and
$\geff(T)=g_\rmii{SM}(T)+g_\rmii{AH}$ counts the degrees of freedom of the SM plasma,
taken from the equation of state of~\cite{Laine:2015kra}, and the $g_\rmii{AH}=4$
degrees of freedom of the Abelian Higgs sector.%
\footnote{%
  At $\Tp=100$~GeV the masses of the top quark and of
  the electroweak bosons, together
  with the interactions, lower $g_\rmii{SM}$, such that $\geff(\Tp)=106.5$ and the
  squared sound speed of the plasma is $\cs^2=0.326$.
}
Using a single temperature for the two sectors assumes that the Abelian Higgs sector is
in thermal equilibrium with the Standard Model (SM) plasma, which requires a portal
coupling
between them that is not included in eq.~\eqref{eq:Lag4d}.
We assume that such a coupling keeps the two sectors in equilibrium
without affecting the dynamics of the transition (see, e.g.,~\cite{Biondini:2026uds}
for the thermalization of a dark Abelian Higgs sector), while for a secluded sector
with its own temperature both the Hubble rate at the transition
and the strength $\alpha$ would change~\cite{Breitbach:2018ddu,Ertas:2021xeh}.

We evaluate the parameters of the transition at the 
percolation temperature $\Tp$, at which
the bubbles of the broken phase form a connected network.
Using the Hubble rate~\eqref{eq:Hubble} of
the symmetric phase,
the fraction of space
that is still in
the symmetric phase at
the temperature $T$ is $P_{\rm f}(T)=e^{-I(T)}$,
with~\cite{Ellis:2018mja,Matuszak:2026xsz}
\begin{equation}
\label{eq:percolation}
  I(T) = \frac{4\pi\vw^3}{3}\int_T^{\Tc}\frac{\dd T'}{T'}\,
  \frac{\Gamma(T')}{3\cs^2(T')H(T')}
  \bigg[\int_T^{T'}\frac{\dd T''}{T''}\,
  \frac{a(T')/a(T'')}{3\cs^2(T'')H(T'')}\bigg]^3
  \,,
\end{equation}
where $\Gamma(T)$ is the nucleation rate~\eqref{eq:Gamma}, $\Tc$ is the critical
temperature, and $\vw$ is the bubble wall velocity.%
\footnote{%
  Bubbles of the broken phase modify $H$ only at
  $\mathcal{O}(\alpha H/\beta)$.
  We refer to~\cite{Matuszak:2026xsz} for a self-consistent treatment.
}
The scale factor and the cooling rate follow from the conservation of entropy, which
gives
$a\propto h_\star^{-1/3}T^{-1}$ and
$-\dd T/\dd t=3\cs^2HT$, where
$h_\star(T)=h_\rmii{SM}(T)+h_\rmii{AH}$
are the entropic degrees of freedom~\cite{Laine:2015kra}
and
$\cs^2=s/(T\,\dd s/\dd T)$ is the squared sound speed.
The percolation temperature $\Tp$ is defined by
$I(\Tp)=0.34$~\cite{Ellis:2018mja,Athron:2022mmm}. 
We also require that the physical volume of
the false vacuum decreases at $\Tp$, i.e.,
$T\,\dd I/\dd T<-1/\cs^2$,
which is a conservative condition for
the completion of the transition~\cite{Ellis:2018mja,Athron:2022mmm}.

Theoretical uncertainties are estimated by varying the renormalization scale $\LamD$
of the EFT.
For each point,
the couplings $g^2$, $\lambda$, and
$\mu^2$ are fixed in
the \MSbar{}
scheme at the input scale $\LamDInput = 1\,\mathrm{GeV}$ and
evolved with their one-loop
renormalization group equations%
\footnote{%
  We include the $\mathcal{O}(g^6)$ of the
  two-loop $\beta_\lambda$~\cite{Ihrig:2019kfv},
  which is of NLO in strong transitions,
  where $\lambda\sim g^4$~\cite{Gould:2026rqz}.
}
to the scale $\LamD$ at which the potential is evaluated, with
$\mu^2(\LamDInput)$ tuned at the central scale $\LamD = \pi T$ such that the
transition percolates at $\Tp = 100\,\mathrm{GeV}$.
This gives the central values of $\alpha$ and $\beta/H$ shown in the plots.
Keeping the same inputs at $\LamDInput$,
we then repeat the computation varying the
renormalization scale in the range
$\LamD = 2^{[-1,1]}\,\pi T$ and
take the spread of
the
results as a proxy for missing higher
orders in our perturbative computation~\cite{Croon:2020cgk}.

Since $\mu^2(\LamDInput)$ is not tuned again,
$\Tp$ varies with $\LamD$, by up to
$\mathcal{O}(1\%)$ for the transitions considered
in sec.~\ref{sec:res}, and
$\alpha$ and $\beta/H$
are evaluated at the new percolation temperature.
The resulting variations
$\Delta\alpha$ and
$\Delta(\beta/H)$ are also of $\mathcal{O}(1\%)$,
since at NLO,
the two-loop terms compensate the running of
the couplings in
$V_\rmii{LO}$ (cf., e.g.,~\cite{Gould:2021oba}), and,
in gradient expansion,
the logarithm of $Z_\rmii{NLO}(\phi)$ compensates
the anomalous dimension of $\phi$ (appendix~\ref{app:NLO}).
All the transitions considered in
our analysis still percolate,
with a decreasing volume of the false vacuum, at both
$\LamD=\{1/2, 2\}\times \pi T$.

With the LO potential of eq.~\eqref{eq:Veff:EFT}, and with the one-loop potential with
daisy resummation~\cite{Arnold:1992rz}, for the same $g^2$ and $\lambda$ at $\LamDInput$
and with $\mu^2(\LamDInput)$ tuned again, the scale variation is larger.
It typically changes
$\alpha$ and $\beta/H$ by $\mathcal{O}(10\%)$.
Nevertheless, also for these potentials, $\gamma_\rmi{max}$ (sec.~\ref{sec:res})
grows with $\alpha$
(cf.\ footnote~\ref{fn:orders}).

\subsection{Gravitational-wave production}
\label{sec:GW}
The strength of the transition at percolation is quantified by~\cite{Hindmarsh:2017gnf,
Giese:2020rtr}
\begin{align}
\label{eq:alpha}
  \alpha(\Tp) \equiv
  \frac{\Delta\theta}{3\,\omega_+}\bigg|_{T=\Tp}
  =
  \frac{1}{\rho_\rmi{rad}}
  \bigg(\Delta V - \frac{T}{4}\,\frac{\dd\Delta V}{\dd T}\bigg)\bigg|_{T=\Tp}
  \,,
\end{align}
where $\Delta\theta = \theta_+ - \theta_-$ is the discontinuity of the pseudo-trace
anomaly $\theta = e - p/c_{s,-}^2$ across the transition,
with the sound speed
$c_{s,-}$ in the broken phase,
$\omega_+ = e_+ + p_+$ is the
enthalpy in the symmetric phase, and
$\Delta V(T) \equiv V_\rmi{eff}(0,T) - V_\rmi{eff}(\phi_\rmi{min}(T),T)$ is
the difference between the effective potential in
the symmetric and in
the broken minimum.
Since in our case $c_{s,-}^2 \simeq 1/3$,
we employ
the second equality, which holds in the bag model for
$\cs^2 = 1/3$~\cite{Tenkanen:2022tly}, with
$\rho_\rmi{rad}$ given in
eq.~\eqref{eq:Hubble}.

The SGWB produced by the transition~\cite{Hindmarsh:2015qta,
Hindmarsh:2017gnf,Caprini:2019egz} depends on $\alpha(\Tp)$, the inverse duration
$\beta/H(\Tp)$ of the transition, and the bubble wall velocity $\vw$.
We assume $\vw=0.8$,
which is the largest wall velocity of
the simulations on which the
template below is based~\cite{Caprini:2024gyk}.%
\footnote{%
  In local thermal equilibrium (LTE)
  for the full SM and the Abelian Higgs sector,
  the walls of all the transitions considered in
  sec.~\ref{sec:res} run away, as we have checked with
  {\tt WallGo}~\cite{Ekstedt:2024fyq} and
  with the snippet of~\cite{Ai:2023see}.
  For only a secluded Abelian Higgs sector,
  $\vw^\rmii{LTE}\simeq0.55$--$0.95$.
  Out of equilibrium, the friction exerted by the particles of the Abelian Higgs sector
  prevents a runaway~\cite{Bodeker:2017cim}, and for $\alpha\lesssim0.05$ it keeps
  the walls from becoming ultrarelativistic~\cite{Bodeker:2009qy}.
}
We describe the GW signal sourced by the bulk motion of the plasma with the template
of~\cite{Caprini:2024gyk}, which is based on Higgsless numerical
simulations~\cite{Jinno:2022mie} of weak, intermediate,
and strong transitions, up to $\alpha=0.5$, and includes the decay of the kinetic energy
of the fluid that these simulations find for intermediate and strong transitions.
Since these simulations neglect the expansion of the Universe, the template is
valid for $\beta/H\gg32$.
We omit the contributions of bubble collisions and turbulence, which is conservative for the detectability.
The length scale of the fluid perturbations is the mean bubble separation
at percolation,
$\Rstar=n_\rmii{B}^{-1/3}$, with
the bubble number density~\cite{Athron:2023xlk}
\begin{equation}
\label{eq:nB}
  n_\rmii{B} = \int_0^{\Tc}\frac{\dd T'}{T'}\,
  \frac{\Gamma(T')\,P_{\rm f}(T')}{3\cs^2(T')H(T')}\,
  \frac{a^3(T')}{a^3(\Tp)}
  \,.
\end{equation}
The fits of the template are given in units of $\beta$,
which we compute from $\Rstar$ with the relation for exponential
nucleation~\cite{Caprini:2024gyk}
\begin{equation}
  \Rstar \beta = (8\pi)^{1/3} \max(\vw,\cs)
  \,.
  \label{eq:beta}
\end{equation}
For exponential nucleation, $\beta$ can also be computed as
$\beta=\dd\ln\Gamma/\dd t$, which
becomes
$\beta/H(\Tp)=-3\cs^2\,T\,\dd\ln\Gamma/\dd T$ at
$T=\Tp$~\cite{Turner:1992tz,Kamionkowski:1993fg}.
The GW spectrum today reads
\begin{equation}
\label{eq:OmegaGW}
  h^2\Ogw(f) = 3\, h^2F_{\rmii{GW},0}\, \tilde\Omega_\rmii{GW}\, K^2_{\rm int}\, \Rstar
  \Hstar\, S(k\Rstar)
  \,,
\end{equation}
where all quantities with $\star$,
except $\Rstar$,
are evaluated at the end of
the transition, when
the vacuum energy has reheated the plasma to
$\Tstar$, given by
$\geff(\Tstar)\Tstar^4=\geff(\Tp)\Tp^4(1+\alpha)$~\cite{Ellis:2018mja,Caprini:2024hue}.
$h^2F_{\rmii{GW},0}=h^2\Omega_\gamma\,(h_0/h_\star)^{4/3}\,\geff/2
\simeq1.63\times10^{-5}$
accounts for the redshift of the GW energy density from
the transition
until today~\cite{Caprini:2024hue,Bringmann:2026xcx},
with the photon density
$h^2\Omega_\gamma=2.473\times10^{-5}$~\cite{Planck:2018vyg} and
the $h_0=3.930$ entropy degrees of freedom~\cite{Escudero:2025kej} today,
$\tilde\Omega_\rmii{GW}$ is the efficiency of GW production measured in the simulations,
and $S$ is the spectral shape, normalized to $\int\dd\ln k\,S=1$.
The factor $K^2_{\rm int}$ takes the place of the product of
the squared kinetic energy fraction of the fluid, $K$, and the duration of the source,
which appears in the templates based on stationary sound waves.
It is the time integral of $K^2$ in the expanding Universe,
\begin{align}
  K^2_{\rm int}&=\int_1^{1+\Hstar\delta\eta_{\rm fin}}
    \frac{\dd\tilde\eta}{\tilde\eta^{\,2}}\,K^2(\tilde\eta)
  \,, &
  K(\tilde\eta)&=K_0
    \left(\frac{\tilde\eta-1+\Delta\tilde\eta_0}{\Delta\tilde\eta_0}\right)^{-b}
  \,,
\end{align}
where $\tilde\eta$ is the conformal time in units of its value at the transition,
$\Delta\tilde\eta_0=11\,\Hstar/\beta$
as in {\tt CosmoGW}~\cite{cosmogw,Stomberg:2025kxf}, and
$\delta\eta_{\rm fin}$ is the duration of the
source in conformal time.
The kinetic energy fraction at the end of the transition,
$K_0=\kappa_0\,\alpha/(1+\alpha)$, and
the decay index $b$ are obtained from
fits to the simulations~\cite{Jinno:2022mie,Caprini:2024gyk}.
For a stationary source, $b=0$, the integral gives
$K_0^2\,\Hstar\delta\eta_{\rm fin}/(1+\Hstar\delta\eta_{\rm fin})$, namely the growth
with the duration of the source cut off by the expansion of the Universe, while for
$b>0$ the decay of the kinetic energy slows down this growth.
We take $\delta\eta_{\rm fin}$ equal to one shock formation time,
$\delta\eta_{\rm fin}=\Rstar/\overline{U}_{\rm f}$, where
$\overline{U}_{\rm f}^2=\kappa_0\,\alpha/(1+\cs^2)$ is
the mean square velocity of the
fluid.%
\footnote{%
  In~\cite{Caprini:2024gyk},
  $\delta\eta_{\rm fin}$ is left free, since for strong
  and some intermediate transitions the GW amplitude keeps growing after the shock time.
  The dashed lines in
  figs.~\ref{fig:gamma} and~\ref{fig:gammamax}
  show the
  $\mathrm{SNR}=\{1,10\}$ contours for
  $\delta\eta_{\rm fin}\to\infty$, which extrapolates the
  decay of $K$ beyond the duration of the simulations.
}
The spectral shape is
a double broken power law
\begin{equation}
  S(k\Rstar) = S_0 \left(\frac{k}{k_1}\right)^{n_1}
  \left[1+\left(\frac{k}{k_1}\right)^{a_1}\right]^{\frac{n_2-n_1}{a_1}}
  \left[1+\left(\frac{k}{k_2}\right)^{a_2}\right]^{\frac{n_3-n_2}{a_2}}
  \,,
\end{equation}
with $n_1=3$, $n_2=1$, $a_1=3.6$, and $a_2=2.4$~\cite{Caprini:2024gyk}, where $S_0$
fixes the normalization and $k$ is the wave number at the transition, related to the
frequency today by $f=(k/2\pi)\,a_\star/a_0$, with
$\Hstar a_\star/a_0\simeq1.67\times10^{-5}\,{\rm Hz}\,(\Tstar/100\,{\rm GeV})$.
We use the values of
$\tilde\Omega_\rmii{GW}$, $\kappa_0$, $b$, $k_1\Rstar$,
$k_2\Rstar$, and $n_3$ obtained in~\cite{Caprini:2024gyk} at $\vw=0.8$ for
$\alpha\in\{0.0046, 0.05, 0.5\}$,
interpolated linearly in $\ln\alpha$,
such that, in the
range $10^{-2}<\alpha<0.5$ considered
in sec.~\ref{sec:res},
the template is never extrapolated.
Finally, the expression of $K^2_{\rm int}$ requires $\Delta\tilde\eta_0<1$, i.e.,
$\beta/H>11$, and we do not use the template below this value.

To quantify the detectability with LISA,
we compute the signal-to-noise ratio (SNR)~\cite{Babak:2021mhe}
\begin{equation}
\label{Eq:SNR}
  {\rm SNR}=\sqrt{T_{\rm obs}}\,
  \sqrt{\int\dd f\left(\frac{h^2\Ogw(f)}{h^2\Omega_{\rm noise}(f)}\right)^2}
  \,,
\end{equation}
with an observation time $T_{\rm obs}=4$~years.
We neglect astrophysical foregrounds~\cite{%
  Cornish:2017vip,Babak:2023lro,Lewicki:2021kmu,
  Pieroni:2020rob,Boileau:2021sni,Hindmarsh:2024ttn}
and
consider only the instrumental noise
of the full instrument,
\begin{equation}
  h^2\Omega_{\rm noise}(f)=\frac{4\pi^2f^3}{3H_0^2/h^2}\,S_h(f)
  \,,
\end{equation}
where
$H_0/h=3.24\times10^{-18}\,{\rm s}^{-1}$ and
$S_h(f)$ is the LISA strain
sensitivity of~\cite{Babak:2021mhe}
(see also~\cite{Robson:2018ifk,Caprini:2019egz}).

\section{Results}
\label{sec:res}
We now study the region of parameter space in which
the Abelian Higgs model undergoes a first-order phase transition.
The model~\eqref{eq:Lag4d} has three input parameters $p=\{g^2,\lambda,\mu^2\}$, which
we take in the \MSbar{} scheme at
the input scale $\LamDInput$
\begin{align}
  \LamDInput &= 1\,\mathrm{GeV}
  \,, &
  \Bigl\{g_0^2,\lambda_0,\mu_0^2\Bigr\} &\equiv
  \Bigl\{g^2(\LamDInput),\lambda(\LamDInput),\mu^2(\LamDInput)\Bigr\}
  \,.
  \label{eq:LamD0}
\end{align}
We leave
$g_0^2$ and $\lambda_0$ free and
vary them over a grid
with step sizes
$\Delta g_0^2=2\times10^{-4}$ and $\Delta\lambda_0=10^{-4}$.
At each point,
$\mu^2_0$ is fixed by
requiring the transition to percolate at
$\Tp=100\,\mathrm{GeV}$.
For each point of the grid,
we then compute
$\alpha(\Tp)$ and
$\beta/H(\Tp)$ as defined
in sec.~\ref{sec:model}.

\begin{figure}[t]
    \centering
    \includegraphics{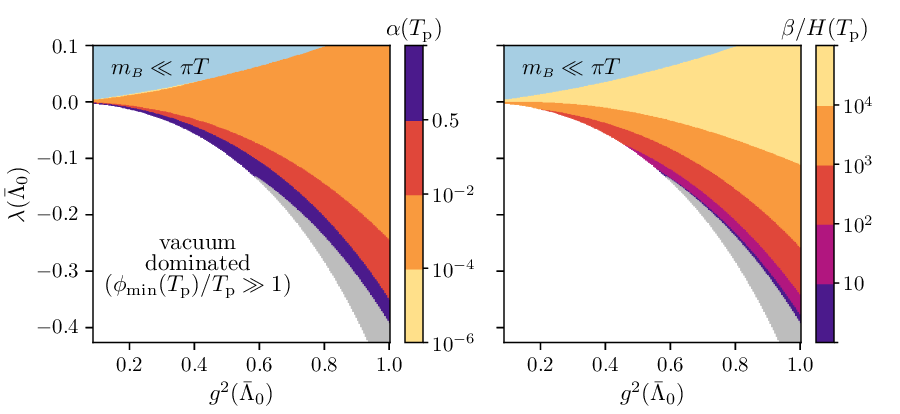}
    \caption{%
      Strength of the transition $\alpha(\Tp)$ (left) and
      its inverse duration $\beta/H(\Tp)$ (right) over
      the scanned region of the parameter
      space $(g_0^2,\lambda_0)$, with $\mu^2(\LamDInput)$ fixed at each point by
      the condition $\Tp=100\,\mathrm{GeV}$.
      In the white region, the broken minimum
      is located at $\phi_\rmi{min}(\Tp)/\Tp\gg1$, and
      the vacuum
      energy dominates over radiation.
      In the gray region,
      the transition percolates but does not complete.
      In the light-blue region,
      the transition at LO is too weak
      for the EFT of sec.~\ref{sec:EFT:strong} ($m_\rmii{$B$}\ll\pi T$).
      The last band of the color bar
      of $\alpha$ shows the transitions with
      $\alpha>0.5$, which we do not consider in the following.
    }
    \label{fig:params}
\end{figure}

We show the value
of $\alpha(\Tp)$ and
of $\beta/H(\Tp)$
over the scanned region in
fig.~\ref{fig:params}.
In the white region below the colored one,
the broken minimum is located at $\phi_\rmi{min}(\Tp)/\Tp\gg1$,
and these transitions would take place in
a Universe dominated by the vacuum energy.
At the gray points along the lower edge of the colored region,
masses $\mu^2$
for which $I(\Tp)=0.34$ at $100\,\mathrm{GeV}$ exist, but
the fraction of space
in the broken phase grows too slowly to compensate for
the expansion of the Universe.
Hence,
the physical volume of the false vacuum is still growing at $\Tp$
and the transition fails to complete~\cite{Ellis:2018mja}.
The region of parameter space that admits
a transition of a given strength
diminishes as the strength increases.
The strongest transitions are confined to
a narrow band along the boundary of the white region.
Therefore, strong transitions are statistically unlikely
since they are realized in
a narrow region of parameter space compared to
the full one.
The inverse duration $\beta/H$ decreases toward the same band, such that
the strongest transitions are also the slowest.

In the following,
we focus on the parameter space
with transitions where
$10^{-2}<\alpha(\Tp)<0.5$.
The lower bound excludes weak transitions, which are
of limited phenomenological interest.
The upper bound corresponds to
the largest $\alpha$ compatible with
the simulations on which
the template of sec.~\ref{sec:GW} is based~\cite{Caprini:2024gyk}.
Within this bound, also
the vacuum energy released during the transition does not
dominate over radiation,
with
$\Delta V_0\lesssim0.5\,\rho_\rmi{rad}(\Tp)$.
For all the transitions in this window, $\beta/H\gtrsim60$, within the range of
validity of the template~\cite{Caprini:2024gyk}.
We present our results in the $(\alpha(\Tp),\beta/H(\Tp))$ plane, and
we compare
them with the regions in which LISA could detect
a potential signal (cf.~sec.~\ref{sec:GW}), i.e.,
where its
SNR~\eqref{Eq:SNR}~\cite{%
  LISACosmologyWorkingGroup:2022jok,Caprini:2019egz}
exceeds 1 and 10 in four years of observation, computed
for $\Tp=100\,\mathrm{GeV}$ and $\vw=0.8$.

\begin{figure}[t]
    \centering
    \includegraphics{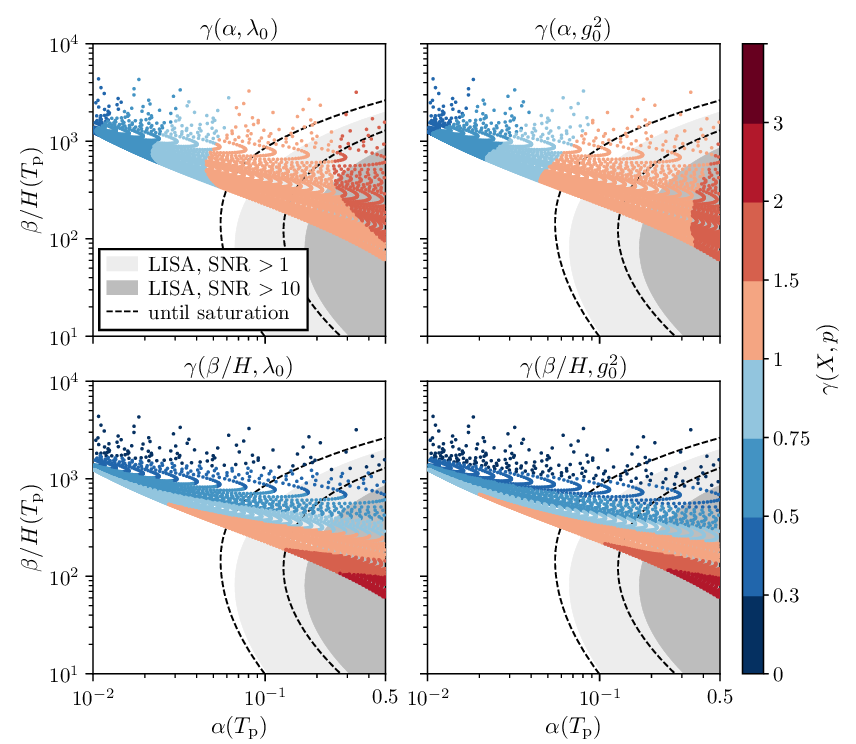}
    \caption{Naturalness parameter $\gamma(X,p)$ of
    eq.~\eqref{eq:gamma} in the $(\alpha(\Tp),\beta/H(\Tp))$ plane,
    for the observables $X=\alpha$ (top panels) and $X=\beta/H$ (bottom panels) and
    for the input parameters $p=\lambda_0$ (left panels) and $p=g_0^2$ (right panels),
    for all the transitions of the scan with $10^{-2}<\alpha(\Tp)<0.5$.
    In the light (dark) gray region, LISA detects the signal with
    $\mathrm{SNR}>1$ ($10$) in four years, for $\vw=0.8$ and $\Tp=100\,\mathrm{GeV}$,
    and the dashed lines show the same contours when the GW production lasts until
    saturation.}
    \label{fig:gamma}
\end{figure}

In fig.~\ref{fig:gamma},
we show
the naturalness parameter $\gamma(X,p)$
for the four combinations of the observables
$X=\{\alpha(\Tp),\,\beta/H(\Tp)\}$
and of the input parameters
$p=\{\lambda_0,\,g_0^2\}$.
We define the single quantity $\gamma_\rmi{max}=\max_{X,p}\gamma(X,p)$,
which signals a lack of naturalness as soon as any of the observables is
anomalously sensitive to any of the input parameters.
As we move into the LISA region, i.e.,
toward stronger transitions,
$\gamma_\rmi{max}$ keeps growing, and
for most of the points inside
the region with $\mathrm{SNR}>10$ we find a lack of naturalness.

\begin{figure}[t]
    \centering
    \includegraphics{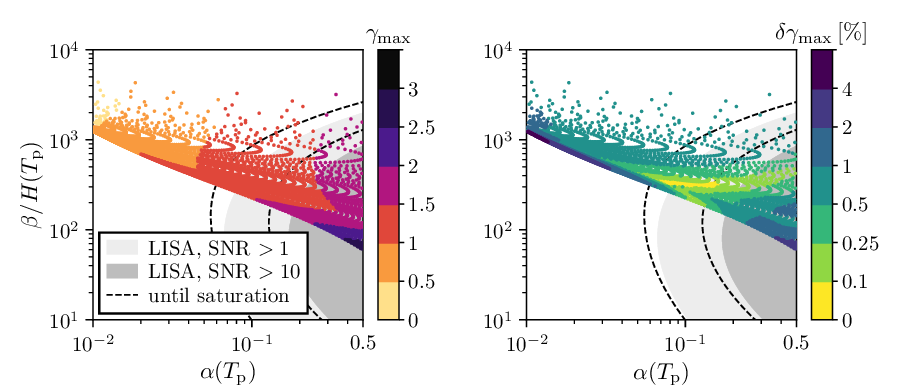}
    \caption{Left: maximum of the naturalness parameter over the observables
    and the input parameters, $\gamma_\rmi{max}=\max_{X,p}\gamma(X,p)$,
    in the $(\alpha(\Tp),\beta/H(\Tp))$ plane.
    Right: its relative uncertainty $\delta\gamma_\rmi{max}$ defined
    in eq.~\eqref{eq:dgamma}, computed by varying the renormalization scale
    in the range $\LamD=2^{[-1,1]}\,\pi T$.
    The gray regions and the dashed lines are as in fig.~\ref{fig:gamma}.}
    \label{fig:gammamax}
\end{figure}

Additionally, since we are interested in the regime of strong transitions,
we could not rely on
high-temperature EFT techniques such as dimensional reduction,
which break down in this regime~\cite{Bernardo:2025vkz,Chala:2024xll}.
We have therefore used the EFT for strong transitions of sec.~\ref{sec:EFT:strong}
at N$^2$LO, and we estimate its theoretical uncertainty
by varying the renormalization scale in the range $\LamD=2^{[-1,1]}\,\pi T$
and by defining, for each point, the relative uncertainty
\begin{equation}
\label{eq:dgamma}
  \delta\gamma = \frac{\max_{\LamD}\bigl|\gamma(\LamD)-\gamma(\pi T)\bigr|}
  {\gamma(\pi T)}
  \,,
\end{equation}
and analogously $\delta\gamma_\rmi{max}$.
The resulting $\gamma_\rmi{max}$ and relative uncertainty $\delta\gamma_\rmi{max}$ are
shown in fig.~\ref{fig:gammamax}.

The right panel
of fig.~\ref{fig:gammamax} shows that
the relative uncertainty
$\delta\gamma_\rmi{max} \sim \mathcal{O}(1\%)$, and that it
is largest for
the weakest transitions and for the slowest transitions at large $\alpha$.
It is therefore sufficiently small to let us establish the growth of
$\gamma_\rmi{max}$.%
\footnote{\label{fn:orders}%
  The
  $\delta\gamma_\rmi{max}$ median decreases order by order
  in the EFT, with
  $\delta\gamma_\rmi{max} \sim \mathcal{O}(1\%)$ at N$^2$LO
  and
  $\delta\gamma_\rmi{max} \sim \mathcal{O}(10\%)$
  for daisy resummation.
  In all tested resummation schemes~\cite{%
    Arnold:1992rz,Kajantie:1995dw,Gould:2026rqz},
  $\gamma_\rmi{max}$ grows toward the LISA region.
}

\begin{figure}[t]
    \centering
    \includegraphics{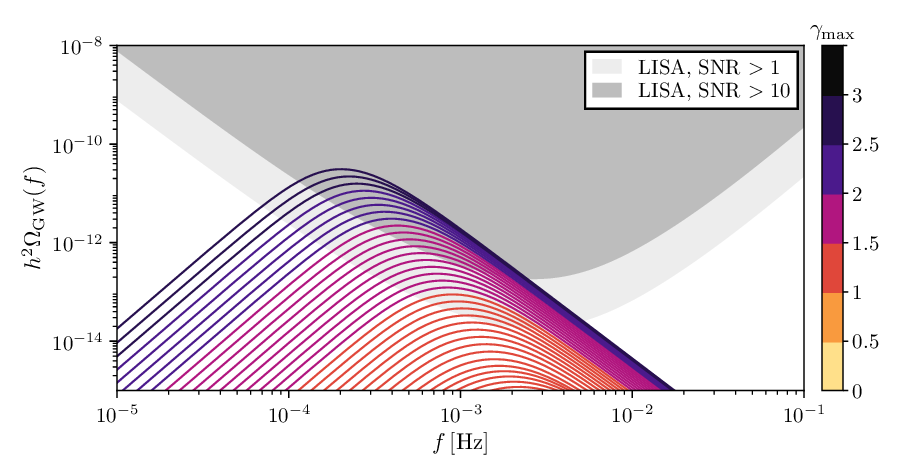}
    \caption{GW spectra $h^2\Ogw(f)$ obtained by fixing,
    for example,
    $g_0^2=1$
    and varying
    $\lambda_0 \in [-0.351, -0.292]$,
    the range with $\alpha(\Tp)<0.5$ and a peak amplitude above $10^{-15}$.
    The color of each spectrum indicates the value of $\gamma_\rmi{max}$,
    computed as in
    fig.~\ref{fig:gammamax}.
    The lower edge of the light (dark) gray region is
    the peak-integrated sensitivity~\cite{Schmitz:2020syl} for $\mathrm{SNR}=1$ ($10$)
    and the spectral shape at $\alpha=0.2$.
    }
    \label{fig:omega}
\end{figure}

The measure $\gamma$ depends on the parametrization of the model, and in particular
on the scale at which the input couplings are defined.
We define them at $\LamDInput=1\,\mathrm{GeV}$, well below the thermal scale.
Strong transitions arise for $\lambda\sim g^4$ at the thermal
scale~\cite{Gould:2026rqz}, and,
along the strip of strong transitions, $\lambda(\pi T)$
is therefore small and changes sign,
as for the family of spectra of
fig.~\ref{fig:omega}.

To verify that our conclusion does not depend on this choice,
we have also defined
the inputs
at $\LamDInput'=100\,\mathrm{GeV}$ and
at $\LamDInput'=\pi\Tp$,
at N$^2$LO as
well as with the LO potential and the one-loop potential with daisy resummation.
In all cases, $\gamma_\rmi{max}\gg1$ in the $\mathrm{SNR}>10$ region and grows with
$\alpha$ in the
LISA region, since its growth originates from the rapid variation of $\alpha$ and
$\beta/H$ close to the boundary of the white region of fig.~\ref{fig:params}, where the
transitions become strong, and
not from the scale at which the couplings are defined.%
\footnote{%
  We verified that, for an appropriate choice of the
  sensitivity definition, the correlation between $\gamma_{\max}$
  and the SNR within the LISA-detectable region remains positive
  for all input renormalization scales
  $\LamDInput\in[1,10^4]$~GeV explored.
  Our claim is therefore independent of the choice of the input renormalization scale.
}
The trend is the same when the inputs are the pole masses of $h$ and $B$, related to
the \MSbar{} parameters by one-loop vacuum
renormalization~\cite{Kajantie:1995dw,Biondini:2026uds}, which amounts to a remapping of
the \MSbar{} parameters.

Finally, in fig.~\ref{fig:omega},
we translate these results into GW spectra,
fixing $g_0^2$ and varying $\lambda_0$.
As $\lambda_0$ decreases and the transition becomes stronger and slower,
the peak amplitude of $h^2\Ogw$ grows by several orders of magnitude
and the peak moves to lower frequencies.
Along this one-parameter family, $\gamma_\rmi{max}$ grows together with the
signal, and it is largest for the spectra that enter the LISA sensitivity region.

The lack of naturalness of strong transitions has, however,
a positive counterpart.
Since $\alpha$ and $\beta/H$ are very sensitive to
the input parameters,
measuring them would constrain these parameters very precisely,
as also found in
the singlet extension of the SM~\cite{Lewicki:2024xan} or
classically conformal models~\cite{Kierkla:2026bnm}.
Indeed,
in our model,
$\alpha$ and $\beta/H$ depend on
$g_0^2$ and $\lambda_0$ mainly through one combination.
A detection by LISA would therefore select
a thin band in the $(g_0^2,\lambda_0)$ plane,
along the boundary of
the region where the transition takes place
(fig.~\ref{fig:params}).

\section{Conclusions}
\label{sec:conclusions}

In this work,
we have applied
a modified Wilson's
naturalness criterion~\cite{Anderson:1994dz}
to cosmological first-order phase transitions.
While the sensitivity parameter $c$ represents a practical realization
of Wilson's concept of naturalness, namely that
the observables of a system should remain
insensitive to small changes of its fundamental parameters,
it captures only the sensitivity to the parameters.
The parameter $\gamma$ compares this sensitivity with its typical value
over the parameter space, and it is therefore more appropriate to discriminate between
a genuinely unnatural choice of parameters and a large, but generic, sensitivity.

We have applied this criterion to the Abelian Higgs model, assuming that the transition
takes place during radiation domination.
We have shown that the GW signal produced by the transition becomes observable by LISA
only at the price of an increasingly unnatural choice of the input parameters.
Indeed, the naturalness parameter grows steadily as we move into the region of parameter
space where the transition is strong enough to be detected,
such that the more observable
the signal is, the less natural the underlying choice of parameters becomes.

A natural extension of this work is
the application of
the criterion~\eqref{eq:gamma} to
other models featuring strong first-order phase transitions.
Of particular interest are
\begin{itemize}
\item
  classically conformal models, in which
  the barrier and the minimum
  of the potential are widely separated and
  a long stage of supercooling can arise
  for large parts of the parameter space~\cite{%
    Konstandin:2011dr,Caprini:2015zlo,Levi:2022bzt}.
\item
  dark-sector transitions proposed to explain
  the signal observed by PTAs.
  In the Abelian Higgs model, reproducing
  the signal measured
  by PTAs requires a precise tuning of the
  couplings, while in the classically conformal version of
  the model the required tuning is much milder~\cite{Bringmann:2026xcx}.
\end{itemize}
The criterion of eq.~\eqref{eq:gamma} would make it possible to quantify
whether a strong signal arises naturally in these scenarios.
The main obstacle in this direction is
the difficulty of obtaining reliable predictions
for $\alpha$ and $\beta/H$ in
the regime of strong transitions,
where perturbative
calculations suffer from large theoretical uncertainties.
For the strong transitions
in the LISA window,
we have tackled this issue
in sec.~\ref{sec:model} and appendix~\ref{app:NLO},
by extending
the EFT framework for strong transitions of~\cite{Gould:2026rqz}
to full NLO and N$^2$LO
for
the effective potential and
the nucleation rate~\cite{Gould:2021ccf}.

Recently developed techniques,
such as
the computation of the thermal effective potential
without high-temperature expansions~\cite{Navarrete:2025yxy} and
thermal resummations based
on partial dressing~\cite{Berthiaume:2026dkt,Li:2026fuy,Zhao:2026tob} or
on the two-particle irreducible effective
action~\cite{Banik:2026ljf,Klose:2026pux},
provide alternative pathways
to extend our analysis
to a broader class of models in
a broad temperature range.

\section*{Acknowledgments}

We thank Tuomas V.I.~Tenkanen and A. Riotto for illuminating discussions.
FB and PS were supported by the Swiss National Science Foundation (SNSF) under grant
\href{https://data.snf.ch/grants/grant/215997}{\tt PZ00P2-215997}.
AI was supported by the SNSF under project number
\href{https://data.snf.ch/grants/grant/213497}{\tt CRSII5-213497}.
The research of AJI is funded by Tamkeen under the NYU Abu Dhabi Research Institute
grant {\tt ADHPG-AD457}.
\medskip

\noindent
{\bf Data availability statement.}
All Feynman diagrams are drawn with {\tt Axodraw}~\cite{Collins:2016aya}.
\medskip

\noindent
{\bf AI disclosure statement.}
During the preparation of this manuscript,
the authors used Claude Opus 5.5 and GPT-6.2 for coding assistance,
language editing, and rephrasing.
The authors take full responsibility for the content of this publication.

\appendix
\renewcommand{\thesection}{\Alph{section}}
\renewcommand{\thesubsection}{\Alph{section}.\arabic{subsection}}
\renewcommand{\theequation}{\Alph{section}.\arabic{equation}}

\section{EFT for strong transitions at higher orders}
\label{app:NLO}

We extend
the LO of eq.~\eqref{eq:Veff:EFT} to
NLO and N$^2$LO,
following~\cite{Gould:2026rqz} for
the effective potential and~\cite{Gould:2021ccf,Hirvonen:2022jba} for
the nucleation rate.
For the Abelian Higgs model,
$V_\rmii{NLO}$ and
$Z$ with all Matsubara modes of $B$
are novel extensions of~\cite{Gould:2026rqz}.
The one-loop master integrals for
the effective potential are given by
\begin{align}
  \label{eq:1loop-master-d}
  J_d(x) &\equiv
    \frac{1}{2}\int_{\pMom}\ln(p^2+x)
  = -\frac{1}{2}\Bigl(\frac{\LamD^2e^{\gamma_\rmii{E}}}{4\pi}\Bigr)^\epsilon
    \frac{x^{\frac{d}{2}}}{(4\pi)^{\frac{d}{2}}}\frac{\Gamma(-\frac{d}{2})}{\Gamma(1)}
  \,, \\
  \label{eq:1loop-master-4d}
  J_4(x) &=
  - \frac{x^2}{4(4\pi)^2}\Bigl(
      \frac{1}{\epsilon}
    + \ln\frac{\LamD^2}{x}
    + \frac{3}{2}
    + \mathcal{O}(\epsilon)
  \Bigr)
  \,, \\
  \label{eq:1loop-master-3d}
  J_3(x) &=
  - \frac{x^{\frac{3}{2}}}{12\pi}
  + \mathcal{O}(\epsilon)
  \,,
\end{align}
where we work in $D = d + 1$ Euclidean dimensions, with $d=3-2\epsilon$ spatial
dimensions, and use the \MSbar{} measure
\begin{align}
  \int_{\pMom} &\equiv
    \Bigl(\frac{e^{\gamma_\rmii{E}}\LamD^2}{4\pi}\Bigr)^\epsilon
    \int\frac{\dd^d\pMom}{(2\pi)^d}
  \,,&
  \Tint{\PMom} &\equiv T\sum_{p_n}\int_{\pMom}
  \,,
\end{align}
where $\PMom\equiv(p_n,\pMom)$ is the Euclidean four-momentum with the bosonic Matsubara
frequencies $p_n=2n\pi T$, and $p=|\pMom|$.

The bosonic logarithmic master integral can be written
as a Coleman--Weinberg vacuum part plus a thermal part,
\begin{eqnarray}
  \label{eq:J:highT:boson}
  J(m_i) &\equiv&
  \frac{1}{2}\Tint{\PMom}\ln(\PMom^2+m_i^2)
  = J_4(m_i^2) + J_b^\T(m_i)
  \nn &=&
  - \frac{m_i^4}{4(4\pi)^2}\Bigl(
      \frac{1}{\epsilon}
    + \ln\frac{\LamD^2}{m_i^2}
    + \frac{3}{2}
    \Bigr)
  + J_b^\T(m_i)
  + \mathcal{O}(\epsilon)
  \nn &\stackrel{m_i\ll T}{=}&
  T^4\biggl[
    - \frac{\zeta_4}{\pi^2}
    + \frac{1}{24}\frac{m_i^2}{T^2}
    - \frac{1}{4(4\pi)^2}\frac{m_i^4}{T^4}\Bigl(
        \frac{1}{\epsilon}
      + \Lb
    \Bigr)
    + \mathcal{O}\Bigl(\frac{m_i^6}{T^6},\epsilon\Bigr)
  \biggr]
  + TJ_3(m_i^2)
  \,,
  \hspace{1cm}
\end{eqnarray}
with $\Lb=2\ln[\LamD e^{\gamma_\rmii{E}}/(4\pi T)]$.
The last term is the zero Matsubara mode, and the thermal part reads
\begin{align}
  \label{eq:Jb}
  J_b^\T(m_i) &=
  - T\int_{\pMom}\ln\bigl(1+n_\rmii{B}(\omega_{p,i})\bigr)
  = T^4\mathcal{J}_b\Bigl(\frac{m_i^2}{T^2}\Bigr)
  \,, \nn
  \mathcal{J}_b(y^2) &=
  \frac{1}{2\pi^2}\int_0^\infty\dd x\,x^2\ln\Bigl(1-e^{-\sqrt{x^2+y^2}}\Bigr)
  \,,
\end{align}
with $\omega_{p,i}\equiv\sqrt{p^2+m_i^2}$ and the Bose distribution function
$n_\rmii{B}(\omega)\equiv1/(e^{\omega/T}-1)$.
The effective masses~\eqref{eq:EFT:masses} and the NLO action contain the 4d master
integrals
\begin{align}
  \label{eq:masters}
  \mathcal{I}_s(m) &= \Tint{\PMom}\frac{1}{[\PMom^2+m^2]^s}
  \,,\nn
  H(m_1,m_2,m_3) &= \Tint{\PMom,\QMom}
    \frac{1}{[\PMom^2+m_1^2][\QMom^2+m_2^2][(\PMom+\QMom)^2+m_3^2]}
  \,,
\end{align}
which are both given in~\cite{Laine:2017hdk,Gould:2026rqz}.

In Landau gauge, $h$ and $\chi$ are massless in hard integrals.
Then, the NLO diagrams~\eqref{eq:Veff:EFT} reduce to $\mathcal{I}_1(m)$ and $H(m,m,0)$,
\begin{align}
  \label{eq:V:NLO}
  V_\rmii{NLO} &=
    \frac{(\mu^2+2\lambda \phi^2)T^2}{12}
  \nn &
  + g^2\Bigl[
      (D-1)\mathcal{I}_1(m_\rmii{$B$})\mathcal{I}_1(0)
    - \frac{\mathcal{I}_1(m_\rmii{$B$})^2}{2}
    - (D-1)\,m_\rmii{$B$}^2H(m_\rmii{$B$},m_\rmii{$B$},0)
  \Bigr]
  \nn[2mm] &
  + \frac{D-1}{2}(\delta Z_\Phi-\delta Z_\rmii{$B$})\,
    m_\rmii{$B$}^2\mathcal{I}_1(m_\rmii{$B$})
  + 2\delta\lambda\,\phi^2\mathcal{I}_1(0)
  \,,
\end{align}
where
\begin{align}
  \delta Z_\Phi &=
    \frac{3g^2}{(4\pi)^2}
    \frac{1}{\epsilon}
\,,&
  \delta Z_\rmii{$B$} &=
    -\frac{g^2}{3(4\pi)^2}
    \frac{1}{\epsilon}
\,,&
  \delta\lambda &=
    \frac{3g^4}{(4\pi)^2}
    \frac{1}{\epsilon}
\,,
\end{align}
and the remaining poles are polynomial in $\phi^2$ and removed in \MSbar.
For $m_\rmii{$B$}\to0$, the two-loop part reproduces the free energy of massless scalar
QED.
With the NLO running, $V_\rmii{LO}+V_\rmii{NLO}$ satisfies the renormalization group
equation at NLO.
At N$^2$LO, the scalar zero modes yield the contribution
\begin{align}
  \label{eq:V:N2LO}
  V_\rmii{N$^2$LO} =
  - \frac{T}{12\pi}\Bigl[
      (\widetilde{m}_h^2)^{3/2}
    + (\widetilde{m}_\chi^2)^{3/2}
  \Bigr]
  \,,
\end{align}
with
the effective masses~\eqref{eq:EFT:masses} of $V_\rmii{LO}$, and
the free energy is evaluated
at $\phi=0$ and
at the numerically determined broken minimum~\cite{Gould:2026rqz}.

\begin{figure}[t]
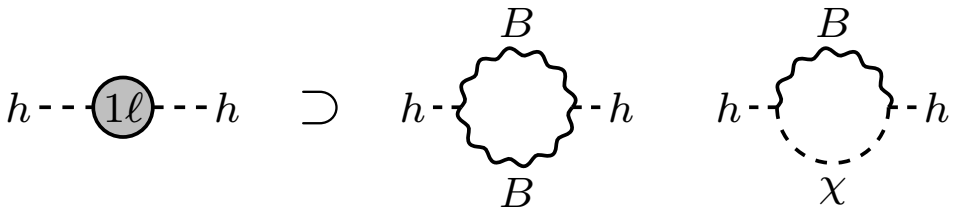

  \centering
  \vspace{2mm}
  $\SPropCircPropn(\Lsr1,h,1\ell)
  \quad\supset\quad
  \TopoSB(\Lsr1,\Agl1,\Agl1,h,B,B)
  \qquad
  \TopoSB(\Lsr1,\Agl1,\Asr1,h,B,\chi)$
  \vspace{2mm}
  \caption{One-loop contributions to the $h$ two-point function
  that enter the field renormalization $Z$ at NLO,
  with dashed lines for $h$ and $\chi$ and wavy lines for $B$.}
  \label{fig:Z}
\end{figure}

To determine the nucleation rate~\eqref{eq:Gamma}, we use its one-loop
form~\cite{Callan:1977pt,Kierkla:2025qyz}, which factorizes into a dynamical
and a statistical part~\cite{Langer:1969bc}, also to all orders~\cite{Ekstedt:2022tqk},
\begin{align}
  \Gamma &=
  \Adyn\, \Astat\,e^{-S_3/T}
  \,, &
  S_3 &=
    S_\rmii{LO}
  + S_\rmii{NLO}
  - C
  \,,
  \label{eq:rate}
\end{align}
where $\Adyn$ is the dynamical prefactor of eq.~\eqref{eq:Gamma} and $\Astat$ the
statistical prefactor,
which contains the one-loop determinants~\cite{Kierkla:2025qyz},
\begin{align}
  \Astat =
    \det\nolimits_\rmii{$S$}
    \det\nolimits_\rmii{$V$}
  \,.
  \label{eq:Astat}
\end{align}
Here, $\det_\rmii{$S$}$ is the one-loop determinant of the fluctuations of $h$ around
the bounce $\phib(r)$ of $V_\rmii{LO}$, $\det_\rmii{$V$}$ is the determinant
of the vector zero modes and of $\chi$, $S_\rmii{LO}$ is the action of $\phib$
with $V_\rmii{LO}$, $S_\rmii{NLO}$ its NLO correction,
and $C$ removes contributions of $\det_\rmii{$V$}$ already contained
in $V_\rmii{LO}$~\cite{Gould:2021ccf, Kierkla:2025qyz}.
The scalar determinant is given by
\begin{align}
  \det\nolimits_\rmii{$S$} &=
  \mathcal{J}_\rmi{tr}
  \bigl|\det\nolimits'\mathcal{O}_h\bigr|^{-\frac{1}{2}}
  \,, &
  \mathcal{J}_\rmi{tr} &=
  \biggl(\frac{S_\rmii{LO}}{2\pi T}\biggr)^{\frac{3}{2}}
  \,,
  \label{eq:detS}
\end{align}
where, for a general mass $m_i^2(\phi)$ evaluated on the bounce $\phib = \phib(r)$ and
in the false vacuum $\phiF=0$,
\begin{align}
  \mathcal{O}_i(\phi) &= -\nabla^2+m_i^2(\phi)
  \,, &
  \det\mathcal{O}_i &\equiv
  \frac{\det\bigl[-\nabla^2+m_i^2(\phib)\bigr]}{
    \det\bigl[-\nabla^2+m_i^2(\phiF)\bigr]}
  \,.
  \label{eq:det:ratio}
\end{align}
For $\mathcal{O}_h$ and $\mathcal{O}_\chi$,
these are the masses
$\widetilde{m}_h^2$ and
$\widetilde{m}_\chi^2$ of eq.~\eqref{eq:EFT:masses}.
A primed determinant denotes the omission of the zero modes, which are
the three translations of the bounce.
Instead, the zero modes are traded for collective coordinates~\cite{%
  Ekstedt:2023sqc,Andreassen:2017rzq,Andreassen:2018ghv,
  Bhattacharya:2024chz,Baratella:2025dum},
which produce the Jacobian $\mathcal{J}_\rmi{tr}$.
Since $[\Adyn]=1$ and $[\det_\rmii{$S$}]=3$,
the scalar part of the prefactor
is often approximated as
$\Adyn\det_\rmii{$S$} \approx T^4$~\cite{Linde:1980tt,Linde:1981zj}.
We do not use this approximation.

At NLO, the action~\eqref{eq:Veff:EFT} contains also the field normalization
$Z_\rmii{NLO}(\phi)$~\cite{Gould:2021ccf,Hirvonen:2022jba}.
As corrections to the LO action, $V_\rmii{NLO}$ and $Z_\rmii{NLO}$ are evaluated
on the LO bounce~\cite{Gould:2021ccf,Hirvonen:2022jba,Lofgren:2021ogg},
\begin{align}
  S_\rmii{NLO} =
  \int_{\vec{r}}\Bigl[\frac{Z_\rmii{NLO}(\phib)}{2}\,\phib'^2
  + V_\rmii{NLO}(\phib)-V_\rmii{NLO}(0)\Bigr]
  \,,
  \label{eq:S3:NLO}
\end{align}
where
$\int_{\vec{r}}\equiv\int\dd^3r=4\pi\int_0^\infty\dd r\,r^2$
for functions of $r=|\vec{r}|$.

From the $\mathcal{O}(p^2)$ term of
the Higgs self-energy in fig.~\ref{fig:Z},
we find
\begin{align}
  Z_\rmii{NLO}(\phi) &=
    \gamma_\phi\ln\frac{m_\rmii{$B$}^2}{\LamD^2}
  + g^2\Bigl[
      - 4R
      - 2uR'
      + 2u\mathcal{J}_b'''
    \Bigr]
  \,, \nn
  R &=
    \frac{1}{u}\Bigl[
        \frac{1}{24}
      - 2\mathcal{J}_b'
      + \frac{\mathcal{J}_b-\mathcal{J}_b(0)}{u}
    \Bigr]
  \,,
  \label{eq:z:NLO}
\end{align}
where $u=m_\rmii{$B$}^2/T^2$,
$R'(u)= \dd R/\dd u$, and
the logarithmic term compensates
the anomalous dimension of $\phi$,
$\gamma_\phi=\dd\ln\phi/\dd\ln\LamD=3g^2/(4\pi)^2$.
In the well-known
high-temperature limit~\cite{%
  Kajantie:1995dw,Lofgren:2021ogg,Hirvonen:2021zej},
\begin{align}
  \label{eq:z:small}
  Z_\rmii{NLO}(\phi) &\stackrel{m_\rmii{$B$}\ll\pi T}{=}
  - \frac{7g^2T}{16\pi m_\rmii{$B$}}
  - \gamma_\phi\Lb
  + \mathcal{O}\Bigl(\frac{g^2m_\rmii{$B$}^2}{T^2}\Bigr)
  \,,
\end{align}
where the first term originates from the zero modes of $B$ and agrees
with~\cite{Lofgren:2021ogg} for $\mD^2 \to 0$.

The zero modes of $B$ thus enter
$S_\rmii{NLO}$ through
$V_\rmii{NLO}$ and
$Z_\rmii{NLO}(\phi)$,
which are the first terms of a gradient expansion.
This expansion fails in the tail of the bubble, where $m_\rmii{$B$}r\lesssim1$, and
for the strongest transitions the strict expansion~\eqref{eq:S3:NLO} is invalidated.
We therefore remove the gradient-expanded zero-mode terms of $B$ from $S_\rmii{NLO}$.
Instead, we keep in $\Astat$, eq.~\eqref{eq:Astat}, the full one-loop determinant of the
zero modes of $B$ on $\phib$~\cite{Kierkla:2025qyz,Kierkla:2025vwp,Bernardo:2026tki},
\begin{align}
  \det\nolimits_\rmii{$V$} &=
  \Vol_{{\rm U}(1)}\,\mathcal{J}_\rmii{G}
  \biggl[\frac{\det\mathcal{O}_{B_0}\det\nolimits'\mathcal{O}_{B\chi}}{
    \bigl(\det\mathcal{O}_\rmi{gh}\bigr)^2}
  \biggr]^{-\frac{1}{2}}
  \,, &
  C &= -T\!\int_{\vec{r}}\frac{m_\rmii{$B$}^3}{4\pi}
  \,,
  \label{eq:S3:zm}
\end{align}
where
$\mathcal{O}_{B_0}$ and 
$\mathcal{O}_\rmi{gh}$ are
the fluctuation operators of
the zero mode of $B_0$ and of the ghosts, with the masses
$m_{B_0}^2 = m_\rmii{$B$}^2+\mD^2$ and
$m_\rmi{gh}^2 = m_\rmii{$B$}^2$, and
$\mathcal{O}_{B\chi}$ is
the $B_i$--$\chi$ mixed operator in
background $R_\xi$ gauge at $\xi=1$.
The primed determinant omits
the zero mode of
$\mathcal{O}_{B\chi}$ from
the U(1) rotation of the bounce.
Traded for a collective coordinate,
this zero mode produces the group volume
$\Vol_{{\rm U}(1)}=2\pi$ and the Jacobian
$\mathcal{J}_\rmii{G}=(N_\chi/2\pi)^{1/2}$, with
$N_\chi=\int_{\vec{r}}\phib^2/T$~\cite{Endo:2017tsz,Bernardo:2026tki}.
On the LO bounce,
$\det_\rmii{$V$}$ is gauge
independent~\cite{%
  Baacke:1999sc,Metaxas:1995ab,Endo:2017tsz,Hirvonen:2021zej}.
We compute the determinants in partial waves
using the Gel'fand--Yaglom theorem~\cite{Gelfand:1959nq}
(or Forman's theorem~\cite{Forman:1987gha,Dunne:2006ct}), and
sum the large partial waves with a fit of their
asymptotic expansion;
cf.~\cite{Kierkla:2025qyz,Kierkla:2025vwp,Bernardo:2026tki}.

While evaluating both
$\det_\rmii{$S$}$ and
$\det_\rmii{$V$}$, we also
adapt~\cite{Baratella:2025dum}
in $d=3$ dimensions
to improve the convergence of
the sum over partial waves.
To this end, we subtract from each partial wave
the first two terms
in the partial-wave expansion, and
add back their sums over all
partial waves in dimensional regularization.
For the ratio~\eqref{eq:det:ratio}, this gives
\begin{align}
  \ln\det\mathcal{O}_i =
  \sum_{l=0}^{\infty}(2l+1)\biggl[
    \ln\frac{\psi_l(r)}{\psi_l^\rmii{F}(r)}\bigg|_{r\to\infty}
  - \frac{\mathcal{M}_1}{2\nu}
  + \frac{\mathcal{M}_3}{8\nu^3}
  \biggr]
  - \frac{\pi^2}{8}\mathcal{M}_3
  \,,
  \label{eq:det:sub}
\end{align}
where $\psi_l$ and $\psi_l^\rmii{F}$ are the regular solutions of the radial equations
of $\mathcal{O}_i(\phib)$ and $\mathcal{O}_i(\phiF)$ with the same behavior at $r\to0$,
and
\begin{align}
  \mathcal{M}_1 &= \int_0^\infty\!\dd r\,r\,\Delta m^2
  \,, &
  \mathcal{M}_3 &=
  \int_0^\infty\!\dd r\,r^3\,\Delta m^2\bigl(\Delta m^2+2m_\rmii{F}^2\bigr)
  \,,
\end{align}
with
$\nu=l+\frac{1}{2}$,
$\Delta m^2=m_i^2(\phib(r))-m_\rmii{F}^2$, and
$m_\rmii{F}^2=m_i^2(\phiF)$.
The linearly divergent sum of
the $\mathcal{M}_1$ term,
$\sum_l 1=\zeta(0,\frac{1}{2})$,
vanishes in dimensional regularization,
while the sum of
the $\mathcal{M}_3$ term is finite,
$\sum_l(2l+1)/(8\nu^3)=\pi^2/8$.
With both subtractions,
the convergence of the sum~\eqref{eq:det:sub} is improved
from $\nu^{-2}$ to $\nu^{-4}$.
In $d=3$,
the ratio~\eqref{eq:det:ratio} is thus finite in dimensional
regularization~\cite{Dunne:2006ct}.
The channels of $\det_\rmii{$V$}$ are treated similarly.
We crosschecked all scalar determinants against
{\tt BubbleDet}~\cite{Ekstedt:2023sqc}.

{\small
  \bibliographystyle{utphys}
  \bibliography{main}

@article{Chala:2024xll,
    author = "Chala, Mikael and Criado, Juan Carlos and Gil, Luis and Miras, Javier L{\'o}pez",
    title = "{Higher-order-operator corrections to phase-transition parameters in dimensional reduction}",
    eprint = "2406.02667",
    archivePrefix = "arXiv",
    primaryClass = "hep-ph",
    doi = "10.1007/JHEP10(2024)025",
    journal = "JHEP",
    volume = "10",
    pages = "025",
    year = "2024"
}

@article{Arnold:1992rz,
    author = "Arnold, Peter Brockway and Espinosa, Olivier",
    title = "{The Effective potential and first order phase transitions: Beyond leading-order}",
    eprint = "hep-ph/9212235",
    archivePrefix = "arXiv",
    reportNumber = "UW-PT-92-18, USM-TH-60",
    doi = "10.1103/PhysRevD.47.3546",
    journal = "Phys. Rev. D",
    volume = "47",
    pages = "3546",
    year = "1993",
    note = "[Erratum: Phys.Rev.D 50, 6662 (1994)]"
}

@article{Han:2023olf,
    author = "Han, Chengcheng and Xie, Ke-Pan and Yang, Jin Min and Zhang, Mengchao",
    title = "{Self-interacting dark matter implied by nano-Hertz gravitational waves}",
    eprint = "2306.16966",
    archivePrefix = "arXiv",
    primaryClass = "hep-ph",
    doi = "10.1103/PhysRevD.109.115025",
    journal = "Phys. Rev. D",
    volume = "109",
    number = "11",
    pages = "115025",
    year = "2024"
}

@article{LISACosmologyWorkingGroup:2022jok,
    author = "Auclair, Pierre and others",
    collaboration = "LISA Cosmology Working Group",
    title = "{Cosmology with the Laser Interferometer Space Antenna}",
    eprint = "2204.05434",
    archivePrefix = "arXiv",
    primaryClass = "astro-ph.CO",
    reportNumber = "LISA CosWG-22-03, FERMILAB-PUB-22-349-SCD",
    doi = "10.1007/s41114-023-00045-2",
    journal = "Living Rev. Rel.",
    volume = "26",
    number = "1",
    pages = "5",
    year = "2023"
}

@article{LISA:2017pwj,
    author = "Amaro-Seoane, Pau and others",
    collaboration = "LISA",
    title = "{Laser Interferometer Space Antenna}",
    eprint = "1702.00786",
    archivePrefix = "arXiv",
    primaryClass = "astro-ph.IM",
    month = "2",
    year = "2017"
}

@article{Gould:2021ccf,
    author = "Gould, Oliver and Hirvonen, Joonas",
    title = "{Effective field theory approach to thermal bubble nucleation}",
    eprint = "2108.04377",
    archivePrefix = "arXiv",
    primaryClass = "hep-ph",
    reportNumber = "HIP-2020-19/TH",
    doi = "10.1103/PhysRevD.104.096015",
    journal = "Phys. Rev. D",
    volume = "104",
    number = "9",
    pages = "096015",
    year = "2021"
}

@article{Tenkanen:2022tly,
    author = "Tenkanen, Tuomas V. I. and van de Vis, Jorinde",
    title = "{Speed of sound in cosmological phase transitions and effect on gravitational waves}",
    eprint = "2206.01130",
    archivePrefix = "arXiv",
    primaryClass = "hep-ph",
    reportNumber = "NORDITA 2022-031, DESY-22-091",
    doi = "10.1007/JHEP08(2022)302",
    journal = "JHEP",
    volume = "08",
    pages = "302",
    year = "2022"
}

@article{Giese:2020rtr,
    author = "Giese, Felix and Konstandin, Thomas and van de Vis, Jorinde",
    title = "{Model-independent energy budget of cosmological first-order phase transitions{\textemdash}A sound argument to go beyond the bag model}",
    eprint = "2004.06995",
    archivePrefix = "arXiv",
    primaryClass = "astro-ph.CO",
    reportNumber = "DESY-20-064",
    doi = "10.1088/1475-7516/2020/07/057",
    journal = "JCAP",
    volume = "07",
    number = "07",
    pages = "057",
    year = "2020"
}

@article{Hirvonen:2021zej,
    author = {Hirvonen, Joonas and L{\"o}fgren, Johan and Ramsey-Musolf, Michael J. and Schicho, Philipp and Tenkanen, Tuomas V. I.},
    title = "{Computing the gauge-invariant bubble nucleation rate in finite temperature effective field theory}",
    eprint = "2112.08912",
    archivePrefix = "arXiv",
    primaryClass = "hep-ph",
    reportNumber = "ACFI-T21-16, HIP-2021-45/TH, NORDITA 2021-111",
    doi = "10.1007/JHEP07(2022)135",
    journal = "JHEP",
    volume = "07",
    pages = "135",
    year = "2022"
}

@article{Ekstedt:2024etx,
    author = "Ekstedt, Andreas and Schicho, Philipp and Tenkanen, Tuomas V. I.",
    title = "{Cosmological phase transitions at three loops: The final verdict on perturbation theory}",
    eprint = "2405.18349",
    archivePrefix = "arXiv",
    primaryClass = "hep-ph",
    reportNumber = "HIP-2024-15/TH",
    doi = "10.1103/PhysRevD.110.096006",
    journal = "Phys. Rev. D",
    volume = "110",
    number = "9",
    pages = "096006",
    year = "2024"
}

@article{Gould:2023ovu,
    author = "Gould, Oliver and Tenkanen, Tuomas V. I.",
    title = "{Perturbative effective field theory expansions for cosmological phase transitions}",
    eprint = "2309.01672",
    archivePrefix = "arXiv",
    primaryClass = "hep-ph",
    reportNumber = "NORDITA 2023-037",
    doi = "10.1007/JHEP01(2024)048",
    journal = "JHEP",
    volume = "01",
    pages = "048",
    year = "2024"
}

@article{Kajantie:1995dw,
    author = "Kajantie, K. and Laine, M. and Rummukainen, K. and Shaposhnikov, Mikhail E.",
    title = "{Generic rules for high temperature dimensional reduction and their application to the standard model}",
    eprint = "hep-ph/9508379",
    archivePrefix = "arXiv",
    reportNumber = "CERN-TH-95-226, HU-TFT-95-50, IUHET-312",
    doi = "10.1016/0550-3213(95)00549-8",
    journal = "Nucl. Phys. B",
    volume = "458",
    pages = "90--136",
    year = "1996"
}

@article{Matsubara:1955ws,
    author = "Matsubara, Takeo",
    title = "{A New approach to quantum statistical mechanics}",
    doi = "10.1143/PTP.14.351",
    journal = "Prog. Theor. Phys.",
    volume = "14",
    pages = "351--378",
    year = "1955"
}

@article{Garny:2012cg,
    author = "Garny, Mathias and Konstandin, Thomas",
    title = "{On the gauge dependence of vacuum transitions at finite temperature}",
    eprint = "1205.3392",
    archivePrefix = "arXiv",
    primaryClass = "hep-ph",
    reportNumber = "DESY-12-073, CERN-PH-TH-2012-127",
    doi = "10.1007/JHEP07(2012)189",
    journal = "JHEP",
    volume = "07",
    pages = "189",
    year = "2012"
}

@article{Kajantie:1999ih,
    author = "Kajantie, K. and Laine, M. and Neuhaus, T. and Rajantie, A. and Rummukainen, K.",
    title = "{Statistical mechanics of vortices from field theory}",
    eprint = "hep-lat/9906028",
    archivePrefix = "arXiv",
    reportNumber = "CERN-TH-99-168, NORDITA-99-24-HE, HIP-98-085-TH",
    doi = "10.1016/S0550-3213(99)00464-2",
    journal = "Nucl. Phys. B",
    volume = "559",
    pages = "395--428",
    year = "1999"
}

@article{Kajantie:1998bg,
    author = "Kajantie, K. and Karjalainen, M. and Laine, M. and Peisa, J. and Rajantie, A.",
    title = "{Thermodynamics of gauge invariant U(1) vortices from lattice Monte Carlo simulations}",
    eprint = "hep-ph/9803367",
    archivePrefix = "arXiv",
    reportNumber = "CERN-TH-98-70, HIP-1998-14-TH",
    doi = "10.1016/S0370-2693(98)00440-7",
    journal = "Phys. Lett. B",
    volume = "428",
    pages = "334--341",
    year = "1998"
}

@article{Kajantie:1998zn,
    author = "Kajantie, K. and Laine, M. and Neuhaus, T. and Peisa, J. and Rajantie, A. and Rummukainen, K.",
    title = "{Vortex tension as an order parameter in three-dimensional U(1) + Higgs theory}",
    eprint = "hep-ph/9809334",
    archivePrefix = "arXiv",
    reportNumber = "CERN-TH-98-295, HIP-1998-60-TH",
    doi = "10.1016/S0550-3213(99)00033-4",
    journal = "Nucl. Phys. B",
    volume = "546",
    pages = "351--365",
    year = "1999"
}

@article{Kierkla:2025vwp,
    author = "Kierkla, Maciej and Ramberg, Nicklas and Schicho, Philipp and Schmitt, Daniel",
    title = "{Thermodynamical uncertainties for primordial black holes from cosmological phase transitions}",
    eprint = "2506.15496",
    archivePrefix = "arXiv",
    primaryClass = "hep-ph",
    reportNumber = "SISSA 07/2025/FISI",
    doi = "10.1103/nj27-ltyg",
    journal = "Phys. Rev. D",
    volume = "113",
    number = "9",
    pages = "095024",
    year = "2026"
}

@article{Hindmarsh:2017qff,
    author = "Hindmarsh, Mark and Lizarraga, Joanes and Urrestilla, Jon and Daverio, David and Kunz, Martin",
    title = "{Scaling from gauge and scalar radiation in Abelian Higgs string networks}",
    eprint = "1703.06696",
    archivePrefix = "arXiv",
    primaryClass = "astro-ph.CO",
    doi = "10.1103/PhysRevD.96.023525",
    journal = "Phys. Rev. D",
    volume = "96",
    number = "2",
    pages = "023525",
    year = "2017"
}

@article{Lewicki:2024sfw,
    author = "Lewicki, Marek and Toczek, Piotr and Vaskonen, Ville",
    title = "{Black holes and gravitational waves from phase transitions in realistic models}",
    eprint = "2412.10366",
    archivePrefix = "arXiv",
    primaryClass = "astro-ph.CO",
    doi = "10.1016/j.dark.2025.102075",
    journal = "Phys. Dark Univ.",
    volume = "50",
    pages = "102075",
    year = "2025"
}

@article{Kajantie:1997vc,
    author = "Kajantie, K. and Karjalainen, M. and Laine, M. and Peisa, J.",
    title = "{Masses and phase structure in the Ginzburg-Landau model}",
    eprint = "cond-mat/9704056",
    archivePrefix = "arXiv",
    reportNumber = "CERN-TH-97-062, CERN-TH-97-62, HD-THEP-97-05",
    doi = "10.1103/PhysRevB.57.3011",
    journal = "Phys. Rev. B",
    volume = "57",
    pages = "3011--3016",
    year = "1998"
}

@article{Hindmarsh:1994re,
    author = "Hindmarsh, M. B. and Kibble, T. W. B.",
    title = "{Cosmic strings}",
    eprint = "hep-ph/9411342",
    archivePrefix = "arXiv",
    reportNumber = "SUSX-TP-94-74, IMPERIAL-TP-94-95-5, NI-94025",
    doi = "10.1088/0034-4885/58/5/001",
    journal = "Rept. Prog. Phys.",
    volume = "58",
    pages = "477--562",
    year = "1995"
}

@article{Herbut:1996ut,
    author = "Herbut, Igor F. and Tesanovic, Zlatko",
    title = "{Critical fluctuations in superconductors and the magnetic field penetration depth}",
    eprint = "cond-mat/9605185",
    archivePrefix = "arXiv",
    doi = "10.1103/PhysRevLett.76.4588",
    journal = "Phys. Rev. Lett.",
    volume = "76",
    pages = "4588",
    year = "1996"
}

@article{Metaxas:1995ab,
    author = "Metaxas, Dimitrios and Weinberg, Erick J.",
    title = "{Gauge independence of the bubble nucleation rate in theories with radiative symmetry breaking}",
    eprint = "hep-ph/9507381",
    archivePrefix = "arXiv",
    reportNumber = "CU-TP-704",
    doi = "10.1103/PhysRevD.53.836",
    journal = "Phys. Rev. D",
    volume = "53",
    pages = "836--843",
    year = "1996"
}

@article{Weinberg:1992ds,
    author = "Weinberg, Erick J.",
    title = "{Vacuum decay in theories with symmetry breaking by radiative corrections}",
    eprint = "hep-ph/9211314",
    archivePrefix = "arXiv",
    reportNumber = "CU-TP-577, NSF-ITP-93-48",
    doi = "10.1103/PhysRevD.47.4614",
    journal = "Phys. Rev. D",
    volume = "47",
    pages = "4614--4627",
    year = "1993"
}

@article{Jaeckel:2016jlh,
    author = "Jaeckel, Joerg and Khoze, Valentin V. and Spannowsky, Michael",
    title = "{Hearing the signal of dark sectors with gravitational wave detectors}",
    eprint = "1602.03901",
    archivePrefix = "arXiv",
    primaryClass = "hep-ph",
    reportNumber = "IPPP-16-12, DCPT-16-24",
    doi = "10.1103/PhysRevD.94.103519",
    journal = "Phys. Rev. D",
    volume = "94",
    number = "10",
    pages = "103519",
    year = "2016"
}

@article{Hindmarsh:2017gnf,
    author = "Hindmarsh, Mark and Huber, Stephan J. and Rummukainen, Kari and Weir, David J.",
    title = "{Shape of the acoustic gravitational wave power spectrum from a first order phase transition}",
    eprint = "1704.05871",
    archivePrefix = "arXiv",
    primaryClass = "astro-ph.CO",
    reportNumber = "HIP-2017-02-TH, HIP-2017-02/TH",
    doi = "10.1103/PhysRevD.96.103520",
    journal = "Phys. Rev. D",
    volume = "96",
    number = "10",
    pages = "103520",
    year = "2017",
    note = "[Erratum: Phys.Rev.D 101, 089902 (2020)]"
}

@article{Hindmarsh:2015qta,
    author = "Hindmarsh, Mark and Huber, Stephan J. and Rummukainen, Kari and Weir, David J.",
    title = "{Numerical simulations of acoustically generated gravitational waves at a first order phase transition}",
    eprint = "1504.03291",
    archivePrefix = "arXiv",
    primaryClass = "astro-ph.CO",
    reportNumber = "HIP-2015-13-TH",
    doi = "10.1103/PhysRevD.92.123009",
    journal = "Phys. Rev. D",
    volume = "92",
    number = "12",
    pages = "123009",
    year = "2015"
}

@article{Hindmarsh:2013xza,
    author = "Hindmarsh, Mark and Huber, Stephan J. and Rummukainen, Kari and Weir, David J.",
    title = "{Gravitational waves from the sound of a first order phase transition}",
    eprint = "1304.2433",
    archivePrefix = "arXiv",
    primaryClass = "hep-ph",
    reportNumber = "HIP-2013-07-TH",
    doi = "10.1103/PhysRevLett.112.041301",
    journal = "Phys. Rev. Lett.",
    volume = "112",
    pages = "041301",
    year = "2014"
}

@article{Bringmann:2026xcx,
    author = "Bringmann, Torsten and Konstandin, Thomas and Matuszak, Jonas and Schmidt-Hoberg, Kai and Tasillo, Carlo",
    title = "{Tuning the violins: dark sector phase transition models for the PTA signal}",
    eprint = "2602.09092",
    archivePrefix = "arXiv",
    primaryClass = "hep-ph",
    reportNumber = "DESY-26-014, P3H-26-009, TTP26-002",
    month = "2",
    year = "2026"
}

@article{Schmitz:2020syl,
    author = "Schmitz, Kai",
    title = "{New Sensitivity Curves for Gravitational-Wave Signals from Cosmological Phase Transitions}",
    eprint = "2002.04615",
    archivePrefix = "arXiv",
    primaryClass = "hep-ph",
    reportNumber = "CERN-TH-2020-018",
    doi = "10.1007/JHEP01(2021)097",
    journal = "JHEP",
    volume = "01",
    pages = "097",
    year = "2021"
}

@article{Coleman:1977py,
    author = "Coleman, Sidney R.",
    title = "{The Fate of the False Vacuum. 1. Semiclassical Theory}",
    reportNumber = "HUTP-77-A004",
    doi = "10.1103/PhysRevD.15.2929",
    journal = "Phys. Rev. D",
    volume = "15",
    pages = "2929--2936",
    year = "1977",
    note = "[Erratum: Phys.Rev.D 16, 1248 (1977)]"
}

@article{Linde:1981zj,
    author = "Linde, Andrei D.",
    title = "{Decay of the False Vacuum at Finite Temperature}",
    reportNumber = "LEBEDEV-81-265",
    doi = "10.1016/0550-3213(83)90072-X",
    journal = "Nucl. Phys. B",
    volume = "216",
    pages = "421",
    year = "1983",
    note = "[Erratum: Nucl.Phys.B 223, 544 (1983)]"
}

@article{Ertas:2021xeh,
    author = "Ertas, Fatih and Kahlhoefer, Felix and Tasillo, Carlo",
    title = "{Turn up the volume: listening to phase transitions in hot dark sectors}",
    eprint = "2109.06208",
    archivePrefix = "arXiv",
    primaryClass = "astro-ph.CO",
    reportNumber = "TTK-21-36, DESY-22-014",
    doi = "10.1088/1475-7516/2022/02/014",
    journal = "JCAP",
    volume = "02",
    number = "02",
    pages = "014",
    year = "2022"
}

@article{Breitbach:2018ddu,
    author = "Breitbach, Moritz and Kopp, Joachim and Madge, Eric and Opferkuch, Toby and Schwaller, Pedro",
    title = "{Dark, Cold, and Noisy: Constraining Secluded Hidden Sectors with Gravitational Waves}",
    eprint = "1811.11175",
    archivePrefix = "arXiv",
    primaryClass = "hep-ph",
    reportNumber = "CERN-TH-2018-255, MITP/18-115",
    doi = "10.1088/1475-7516/2019/07/007",
    journal = "JCAP",
    volume = "07",
    pages = "007",
    year = "2019"
}

@article{Caprini:2024gyk,
    author = "Caprini, Chiara and Jinno, Ryusuke and Konstandin, Thomas and Roper Pol, Alberto and Rubira, Henrique and Stomberg, Isak",
    title = "{Gravitational waves from first-order phase transitions: from weak to strong}",
    eprint = "2409.03651",
    archivePrefix = "arXiv",
    primaryClass = "gr-qc",
    reportNumber = "KOBE-COSMO-24-03, TUM-HEP-1522/24, DESY-24-131, CERN-TH-2025-072",
    doi = "10.1007/JHEP07(2025)217",
    journal = "JHEP",
    volume = "07",
    pages = "217",
    year = "2025"
}

@article{Caprini:2019egz,
    author = "Caprini, Chiara and others",
    title = "{Detecting gravitational waves from cosmological phase transitions with LISA: an update}",
    eprint = "1910.13125",
    archivePrefix = "arXiv",
    primaryClass = "astro-ph.CO",
    reportNumber = "DESY-19-159, IPPP/19/27, HIP-2019-14/TH, MITP/19-066, IFT-UAM/CSIC-19-139",
    doi = "10.1088/1475-7516/2020/03/024",
    journal = "JCAP",
    volume = "03",
    pages = "024",
    year = "2020"
}

@article{Schwaller:2015tja,
    author = "Schwaller, Pedro",
    title = "{Gravitational Waves from a Dark Phase Transition}",
    eprint = "1504.07263",
    archivePrefix = "arXiv",
    primaryClass = "hep-ph",
    reportNumber = "CERN-PH-TH-2015-093",
    doi = "10.1103/PhysRevLett.115.181101",
    journal = "Phys. Rev. Lett.",
    volume = "115",
    number = "18",
    pages = "181101",
    year = "2015"
}

@article{Bernardo:2025vkz,
    author = "Bernardo, Fabio and Klose, Philipp and Schicho, Philipp and Tenkanen, Tuomas V. I.",
    title = "{Higher-dimensional operators at finite temperature affect gravitational-wave predictions}",
    eprint = "2503.18904",
    archivePrefix = "arXiv",
    primaryClass = "hep-ph",
    reportNumber = "HIP-2025-6/TH",
    doi = "10.1007/JHEP08(2025)109",
    journal = "JHEP",
    volume = "08",
    pages = "109",
    year = "2025"
}

@article{Braaten:1995cm,
    author = "Braaten, Eric and Nieto, Agustin",
    title = "{Effective field theory approach to high temperature thermodynamics}",
    eprint = "hep-ph/9501375",
    archivePrefix = "arXiv",
    reportNumber = "NUHEP-TH-95-2",
    doi = "10.1103/PhysRevD.51.6990",
    journal = "Phys. Rev. D",
    volume = "51",
    pages = "6990--7006",
    year = "1995"
}

@article{Iovino:2025tcv,
    author = "Iovino, A. J. and Riotto, A.",
    title = "{Are primordial black holes truly fine-tuned?}",
    eprint = "2512.19668",
    archivePrefix = "arXiv",
    primaryClass = "astro-ph.CO",
    doi = "10.1088/1475-7516/2026/07/047",
    journal = "JCAP",
    volume = "07",
    pages = "047",
    year = "2026"
}

@article{Coleman:1973jx,
    author = "Coleman, Sidney R. and Weinberg, Erick J.",
    title = "{Radiative Corrections as the Origin of Spontaneous Symmetry Breaking}",
    doi = "10.1103/PhysRevD.7.1888",
    journal = "Phys. Rev. D",
    volume = "7",
    pages = "1888--1910",
    year = "1973"
}

@article{Planck:2018vyg,
    author = "Aghanim, N. and others",
    collaboration = "Planck",
    title = "{Planck 2018 results. VI. Cosmological parameters}",
    eprint = "1807.06209",
    archivePrefix = "arXiv",
    primaryClass = "astro-ph.CO",
    doi = "10.1051/0004-6361/201833910",
    journal = "Astron. Astrophys.",
    volume = "641",
    pages = "A6",
    year = "2020",
    note = "[Erratum: Astron.Astrophys. 652, C4 (2021)]"
}

@article{Marzola:2017jzl,
    author = "Marzola, Luca and Racioppi, Antonio and Vaskonen, Ville",
    title = "{Phase transition and gravitational wave phenomenology of scalar conformal extensions of the Standard Model}",
    eprint = "1704.01034",
    archivePrefix = "arXiv",
    primaryClass = "hep-ph",
    doi = "10.1140/epjc/s10052-017-4996-1",
    journal = "Eur. Phys. J. C",
    volume = "77",
    number = "7",
    pages = "484",
    year = "2017"
}

@article{Carr:2020gox,
    author = "Carr, Bernard and Kohri, Kazunori and Sendouda, Yuuiti and Yokoyama, Jun'ichi",
    title = "{Constraints on primordial black holes}",
    eprint = "2002.12778",
    archivePrefix = "arXiv",
    primaryClass = "astro-ph.CO",
    reportNumber = "RESCEU-03/20; KEK-Cosmo-249; KEK-TH-2199; IPMU20-0024",
    doi = "10.1088/1361-6633/ac1e31",
    journal = "Rept. Prog. Phys.",
    volume = "84",
    number = "11",
    pages = "116902",
    year = "2021"
}

@article{Musco:2020jjb,
    author = "Musco, Ilia and De Luca, Valerio and Franciolini, Gabriele and Riotto, Antonio",
    title = "{Threshold for primordial black holes. II. A simple analytic prescription}",
    eprint = "2011.03014",
    archivePrefix = "arXiv",
    primaryClass = "astro-ph.CO",
    doi = "10.1103/PhysRevD.103.063538",
    journal = "Phys. Rev. D",
    volume = "103",
    number = "6",
    pages = "063538",
    year = "2021"
}

@article{Cole:2023wyx,
    author = "Cole, Philippa S. and Gow, Andrew D. and Byrnes, Christian T. and Patil, Subodh P.",
    title = "{Primordial black holes from single-field inflation: a fine-tuning audit}",
    eprint = "2304.01997",
    archivePrefix = "arXiv",
    primaryClass = "astro-ph.CO",
    doi = "10.1088/1475-7516/2023/08/031",
    journal = "JCAP",
    volume = "08",
    pages = "031",
    year = "2023"
}

@article{Carr:1975qj,
    author = "Carr, Bernard J.",
    title = "{The Primordial black hole mass spectrum}",
    doi = "10.1086/153853",
    journal = "Astrophys. J.",
    volume = "201",
    pages = "1--19",
    year = "1975"
}

@article{Musco:2018rwt,
    author = "Musco, Ilia",
    title = "{Threshold for primordial black holes: Dependence on the shape of the cosmological perturbations}",
    eprint = "1809.02127",
    archivePrefix = "arXiv",
    primaryClass = "gr-qc",
    doi = "10.1103/PhysRevD.100.123524",
    journal = "Phys. Rev. D",
    volume = "100",
    number = "12",
    pages = "123524",
    year = "2019"
}

@article{Babak:2021mhe,
    author = "Babak, Stanislav and Petiteau, Antoine and Hewitson, Martin",
    title = "{LISA Sensitivity and SNR Calculations}",
    eprint = "2108.01167",
    year = "2021"
}

@article{Anderson:1994dz,
    author = "Anderson, Greg W. and Castano, Diego J.",
    title = "{Measures of fine tuning}",
    eprint = "hep-ph/9409419",
    archivePrefix = "arXiv",
    reportNumber = "MIT-CTP-2350",
    doi = "10.1016/0370-2693(95)00051-L",
    journal = "Phys. Lett. B",
    volume = "347",
    pages = "300--308",
    year = "1995"
}

@article{Gouttenoire:2026qit,
    author = "Gouttenoire, Yann and Lewicki, Marek and Toczek, Piotr and Vaskonen, Ville",
    title = "{Linear Perturbation Theory for Cosmological First-Order Phase Transitions}",
    eprint = "2612.13696",
    archivePrefix = "arXiv",
    primaryClass = "astro-ph.CO",
    month = "12",
    year = "2026"
}

@article{Gouttenoire:2026vgf,
    author = "Gouttenoire, Yann and Lewicki, Marek and Toczek, Piotr and Vaskonen, Ville",
    title = "{Bubble Walls Revive Primordial Black Holes from Supercooled Phase Transitions}",
    eprint = "2612.13695",
    archivePrefix = "arXiv",
    primaryClass = "astro-ph.CO",
    month = "12",
    year = "2026"
}

@article{Anderson:1994tr,
    author = "Anderson, Greg W. and Castano, Diego J.",
    title = "{Naturalness and superpartner masses or when to give up on weak scale supersymmetry}",
    eprint = "hep-ph/9412322",
    archivePrefix = "arXiv",
    reportNumber = "MIT-CTP-2369",
    doi = "10.1103/PhysRevD.52.1693",
    journal = "Phys. Rev. D",
    volume = "52",
    pages = "1693--1700",
    year = "1995"
}

@article{Anderson:1996ew,
    author = "Anderson, Greg W. and Castano, Diego J. and Riotto, Antonio",
    title = "{Naturalness Lowers the Upper Bound on the Lightest Higgs Boson Mass in Supersymmetry}",
    eprint = "hep-ph/9609463",
    archivePrefix = "arXiv",
    reportNumber = "FERMILAB-PUB-96-147-T, FSU-HEP-960926",
    doi = "10.1103/PhysRevD.55.2950",
    journal = "Phys. Rev. D",
    volume = "55",
    pages = "2950--2954",
    year = "1997"
}

@article{Susskind:1978ms,
    author = "Susskind, Leonard",
    title = "{Dynamics of Spontaneous Symmetry Breaking in the Weinberg-Salam Theory}",
    reportNumber = "SLAC-PUB-2142",
    doi = "10.1103/PhysRevD.20.2619",
    journal = "Phys. Rev. D",
    volume = "20",
    pages = "2619--2625",
    year = "1979"
}

@article{Aljazaeri:2026tji,
    author = "Aljazaeri, Amirah and Byrnes, Christian T.",
    title = "{Fine-tuning in mixed Dark Matter models with Primordial Black Hole relics}",
    eprint = "2608.10977",
    archivePrefix = "arXiv",
    primaryClass = "astro-ph.CO",
    month = "8",
    year = "2026"
}

@article{Anderson:1995cp,
    author = "Anderson, Greg W. and Castano, Diego J.",
    title = "{Challenging weak scale supersymmetry at colliders}",
    eprint = "hep-ph/9509212",
    archivePrefix = "arXiv",
    reportNumber = "MIT-CTP-2464",
    doi = "10.1103/PhysRevD.53.2403",
    journal = "Phys. Rev. D",
    volume = "53",
    pages = "2403--2410",
    year = "1996"
}

@article{Athron:2022mmm,
    author = "Athron, Peter and Bal{\'a}zs, Csaba and Morris, Lachlan",
    title = "{Supercool subtleties of cosmological phase transitions}",
    eprint = "2212.07559",
    archivePrefix = "arXiv",
    primaryClass = "hep-ph",
    doi = "10.1088/1475-7516/2023/03/006",
    journal = "JCAP",
    volume = "03",
    pages = "006",
    year = "2023"
}

@article{Athron:2023xlk,
    author = "Athron, Peter and Bal{\'a}zs, Csaba and Fowlie, Andrew and Morris, Lachlan and Wu, Lei",
    title = "{Cosmological phase transitions: From perturbative particle physics to gravitational waves}",
    eprint = "2305.02357",
    archivePrefix = "arXiv",
    primaryClass = "hep-ph",
    doi = "10.1016/j.ppnp.2023.104094",
    journal = "Prog. Part. Nucl. Phys.",
    volume = "135",
    pages = "104094",
    year = "2024"
}

@article{Baldes:2020kam,
    author = "Baldes, Iason and Gouttenoire, Yann and Sala, Filippo",
    title = "{String Fragmentation in Supercooled Confinement and Implications for Dark Matter}",
    eprint = "2007.08440",
    archivePrefix = "arXiv",
    primaryClass = "hep-ph",
    reportNumber = "DESY-20-122",
    doi = "10.1007/JHEP04(2021)278",
    journal = "JHEP",
    volume = "04",
    pages = "278",
    year = "2021"
}

@article{Baldes:2021aph,
    author = "Baldes, Iason and Gouttenoire, Yann and Sala, Filippo and Servant, G{\'e}raldine",
    title = "{Supercool composite Dark Matter beyond 100 TeV}",
    eprint = "2110.13926",
    archivePrefix = "arXiv",
    primaryClass = "hep-ph",
    reportNumber = "ULB-TH/21-17; DESY 21-172, ULB-TH/21-17, DESY 21-172",
    doi = "10.1007/JHEP07(2022)084",
    journal = "JHEP",
    volume = "07",
    pages = "084",
    year = "2022"
}

@article{Barbieri:1987fn,
    author = "Barbieri, Riccardo and Giudice, G. F.",
    title = "{Upper Bounds on Supersymmetric Particle Masses}",
    reportNumber = "CERN-TH-4825/87",
    doi = "10.1016/0550-3213(88)90171-X",
    journal = "Nucl. Phys. B",
    volume = "306",
    pages = "63--76",
    year = "1988"
}

@article{Barbieri:1988zs,
    author = "Barbieri, Riccardo and Frigeni, M. and Giudice, G. F.",
    title = "{Dark Matter Neutralinos in Supergravity Theories}",
    reportNumber = "IFUP-TH-8-88-REV, IFUP-TH-8-88",
    doi = "10.1016/0550-3213(89)90404-5",
    journal = "Nucl. Phys. B",
    volume = "313",
    pages = "725--735",
    year = "1989"
}

@article{Caprini:2015zlo,
    author = "Caprini, Chiara and others",
    title = "{Science with the space-based interferometer eLISA. II: Gravitational waves from cosmological phase transitions}",
    eprint = "1512.06239",
    archivePrefix = "arXiv",
    primaryClass = "astro-ph.CO",
    reportNumber = "DESY-15-246",
    doi = "10.1088/1475-7516/2016/04/001",
    journal = "JCAP",
    volume = "04",
    pages = "001",
    year = "2016"
}

@article{Caprini:2018mtu,
    author = "Caprini, Chiara and Figueroa, Daniel G.",
    title = "{Cosmological backgrounds of gravitational waves}",
    eprint = "1801.04268",
    archivePrefix = "arXiv",
    primaryClass = "astro-ph.CO",
    doi = "10.1088/1361-6382/aac608",
    journal = "Class. Quant. Grav.",
    volume = "35",
    number = "16",
    pages = "163001",
    year = "2018"
}

@article{Caprini:2024hue,
    author = "Caprini, Chiara and Jinno, Ryusuke and Lewicki, Marek and Madge, Eric and Merchand, Marco and Nardini, Germano and Pieroni, Mauro and Roper Pol, Alberto and Vaskonen, Ville",
    collaboration = "LISA Cosmology Working Group",
    title = "{Gravitational waves from first-order phase transitions in LISA: reconstruction pipeline and physics interpretation}",
    eprint = "2403.03723",
    archivePrefix = "arXiv",
    primaryClass = "astro-ph.CO",
    reportNumber = "LISA-COSWG-24-01, CERN-TH-2024-029",
    doi = "10.1088/1475-7516/2024/10/020",
    journal = "JCAP",
    volume = "10",
    pages = "020",
    year = "2024"
}

@article{Croon:2020cgk,
    author = "Croon, Djuna and Gould, Oliver and Schicho, Philipp and Tenkanen, Tuomas V. I. and White, Graham",
    title = "{Theoretical uncertainties for cosmological first-order phase transitions}",
    eprint = "2009.10080",
    archivePrefix = "arXiv",
    primaryClass = "hep-ph",
    reportNumber = "HIP-2020-26/TH",
    doi = "10.1007/JHEP04(2021)055",
    journal = "JHEP",
    volume = "04",
    pages = "055",
    year = "2021"
}

@article{DelGrosso:2026bkp,
    author = "Del Grosso, Loris and Urbano, Alfredo and Ziccolella, Marcello",
    title = "{Reconciling Starobinsky inflation with ACT data}",
    eprint = "2607.09808",
    archivePrefix = "arXiv",
    primaryClass = "hep-ph",
    doi = "10.1103/1znv-zjgd",
    journal = "Phys. Rev. D",
    volume = "114",
    number = "8",
    pages = "083522",
    year = "2026"
}

@article{Dimopoulos:1995mi,
    author = "Dimopoulos, S. and Giudice, G. F.",
    title = "{Naturalness constraints in supersymmetric theories with nonuniversal soft terms}",
    eprint = "hep-ph/9507282",
    archivePrefix = "arXiv",
    reportNumber = "CERN-TH-95-188",
    doi = "10.1016/0370-2693(95)00961-J",
    journal = "Phys. Lett. B",
    volume = "357",
    pages = "573--578",
    year = "1995"
}

@article{Ellis:1986yg,
    author = "Ellis, John R. and Enqvist, K. and Nanopoulos, Dimitri V. and Zwirner, F.",
    title = "{Observables in Low-Energy Superstring Models}",
    reportNumber = "CERN-TH-4350-86",
    doi = "10.1142/S0217732386000105",
    journal = "Mod. Phys. Lett. A",
    volume = "1",
    pages = "57",
    year = "1986"
}

@article{Ellis:2018mja,
    author = "Ellis, John and Lewicki, Marek and No, Jos{\'e} Miguel",
    title = "{On the Maximal Strength of a First-Order Electroweak Phase Transition and its Gravitational Wave Signal}",
    eprint = "1809.08242",
    archivePrefix = "arXiv",
    primaryClass = "hep-ph",
    reportNumber = "KCL-PH-TH/2018-46, CERN-TH/2018-197, IFT-UAM/CSIC-18-94, CERN-TH-2018-197",
    doi = "10.1088/1475-7516/2019/04/003",
    journal = "JCAP",
    volume = "04",
    pages = "003",
    year = "2019"
}

@article{Ellis:2019oqb,
    author = "Ellis, John and Lewicki, Marek and No, Jos{\'e} Miguel and Vaskonen, Ville",
    title = "{Gravitational wave energy budget in strongly supercooled phase transitions}",
    eprint = "1903.09642",
    archivePrefix = "arXiv",
    primaryClass = "hep-ph",
    reportNumber = "KCL-PH-TH/2019-32, CERN-TH-2019-032, IFT-UAM/CSIC-19-32",
    doi = "10.1088/1475-7516/2019/06/024",
    journal = "JCAP",
    volume = "06",
    pages = "024",
    year = "2019"
}

@article{Ellis:2020nnr,
    author = "Ellis, John and Lewicki, Marek and Vaskonen, Ville",
    title = "{Updated predictions for gravitational waves produced in a strongly supercooled phase transition}",
    eprint = "2007.15586",
    archivePrefix = "arXiv",
    primaryClass = "astro-ph.CO",
    reportNumber = "KCL-PH-TH/2020-40, CERN-TH-2020-129",
    doi = "10.1088/1475-7516/2020/11/020",
    journal = "JCAP",
    volume = "11",
    pages = "020",
    year = "2020"
}

@article{Franciolini:2025ztf,
    author = "Franciolini, Gabriele and Gouttenoire, Yann and Jinno, Ryusuke",
    title = "{Curvature Perturbations from First-Order Phase Transitions: Implications to Black Holes and Gravitational Waves}",
    eprint = "2503.01962",
    archivePrefix = "arXiv",
    primaryClass = "hep-ph",
    reportNumber = "CERN-TH-2025-044, KOBE-COSMO-25-05",
    doi = "10.1103/tfcx-kzqx",
    journal = "Phys. Rev. Lett.",
    volume = "136",
    number = "17",
    pages = "171404",
    year = "2026"
}

@article{Gangopadhyay:2026mck,
    author = "Gangopadhyay, Mayukh R.",
    title = "{Primordial Black Hole Formation in Rastall Gravity: Shifted Collapse Threshold and Exponential Abundance Sensitivity}",
    eprint = "2602.19826",
    archivePrefix = "arXiv",
    primaryClass = "astro-ph.CO",
    doi = "10.1016/j.dark.2026.102332",
    journal = "Phys. Dark Univ.",
    volume = "52",
    pages = "102332",
    year = "2026"
}

@article{Giudice:2008bi,
    author = "Giudice, Gian Francesco",
    editor = "Kane, Gordon and Pierce, Aaron",
    title = "{Naturally Speaking: The Naturalness Criterion and Physics at the LHC}",
    eprint = "0801.2562",
    archivePrefix = "arXiv",
    primaryClass = "hep-ph",
    doi = "10.1142/9789812779762_0010",
    pages = "155--178",
    month = "1",
    year = "2008"
}

@inbook{Giudice:2017pzm,
    author = "Giudice, Gian Francesco",
    editor = "Levy, Aharon and Forte, Stefano and Ridolfi, Giovanni",
    title = "{The Dawn of the Post-Naturalness Era}",
    booktitle = "{From My Vast Repertoire ...}: {Guido Altarelli's Legacy}",
    eprint = "1710.07663",
    archivePrefix = "arXiv",
    primaryClass = "physics.hist-ph",
    reportNumber = "CERN-TH-2017-205",
    doi = "10.1142/9789813238053_0013",
    pages = "267--292",
    year = "2019"
}

@article{Gouttenoire:2021kjv,
    author = "Gouttenoire, Yann and Jinno, Ryusuke and Sala, Filippo",
    title = "{Friction pressure on relativistic bubble walls}",
    eprint = "2112.07686",
    archivePrefix = "arXiv",
    primaryClass = "hep-ph",
    reportNumber = "DESY-21-147, IFT-UAM/CSIC-21-146",
    doi = "10.1007/JHEP05(2022)004",
    journal = "JHEP",
    volume = "05",
    pages = "004",
    year = "2022"
}

@article{Gouttenoire:2023bqy,
    author = "Gouttenoire, Yann",
    title = "{First-Order Phase Transition Interpretation of Pulsar Timing Array Signal Is Consistent with Solar-Mass Black Holes}",
    eprint = "2307.04239",
    archivePrefix = "arXiv",
    primaryClass = "hep-ph",
    doi = "10.1103/PhysRevLett.131.171404",
    journal = "Phys. Rev. Lett.",
    volume = "131",
    number = "17",
    pages = "171404",
    year = "2023"
}

@article{Gouttenoire:2023naa,
    author = "Gouttenoire, Yann and Volansky, Tomer",
    title = "{Primordial black holes from supercooled phase transitions}",
    eprint = "2305.04942",
    archivePrefix = "arXiv",
    primaryClass = "hep-ph",
    doi = "10.1103/PhysRevD.110.043514",
    journal = "Phys. Rev. D",
    volume = "110",
    number = "4",
    pages = "043514",
    year = "2024"
}

@article{Hindmarsh:2020hop,
    author = {Hindmarsh, Mark B. and L{\"u}ben, Marvin and Lumma, Johannes and Pauly, Martin},
    title = "{Phase transitions in the early universe}",
    eprint = "2008.09136",
    archivePrefix = "arXiv",
    primaryClass = "astro-ph.CO",
    reportNumber = "MPP-2020-163, HIP-2020-27/TH",
    doi = "10.21468/SciPostPhysLectNotes.24",
    journal = "SciPost Phys. Lect. Notes",
    volume = "24",
    pages = "1",
    year = "2021"
}

@article{Hogan:1986dsh,
    author = "Hogan, C. J.",
    title = "{Gravitational radiation from cosmological phase transitions}",
    doi = "10.1093/mnras/218.4.629",
    journal = "Mon. Not. Roy. Astron. Soc.",
    volume = "218",
    number = "4",
    pages = "629--636",
    year = "1986"
}

@article{Kamionkowski:1993fg,
    author = "Kamionkowski, Marc and Kosowsky, Arthur and Turner, Michael S.",
    title = "{Gravitational radiation from first order phase transitions}",
    eprint = "astro-ph/9310044",
    archivePrefix = "arXiv",
    reportNumber = "IASSNS-HEP-93-44, FERMILAB-PUB-93-235-A",
    doi = "10.1103/PhysRevD.49.2837",
    journal = "Phys. Rev. D",
    volume = "49",
    pages = "2837--2851",
    year = "1994"
}

@article{Konstandin:2011dr,
    author = "Konstandin, Thomas and Servant, Geraldine",
    title = "{Cosmological Consequences of Nearly Conformal Dynamics at the TeV scale}",
    eprint = "1104.4791",
    archivePrefix = "arXiv",
    primaryClass = "hep-ph",
    doi = "10.1088/1475-7516/2011/12/009",
    journal = "JCAP",
    volume = "12",
    pages = "009",
    year = "2011"
}

@article{Kosowsky:1991ua,
    author = "Kosowsky, Arthur and Turner, Michael S. and Watkins, Richard",
    title = "{Gravitational Radiation from Colliding Vacuum Bubbles}",
    reportNumber = "FERMILAB-PUB-91-323-A",
    doi = "10.1103/PhysRevD.45.4514",
    journal = "Phys. Rev. D",
    volume = "45",
    pages = "4514--4535",
    year = "1992"
}

@article{Kosowsky:1992rz,
    author = "Kosowsky, Arthur and Turner, Michael S. and Watkins, Richard",
    title = "{Gravitational Waves from First Order Cosmological Phase Transitions}",
    reportNumber = "FERMILAB-PUB-91-333-A-REV, FERMILAB-PUB-91-333-A",
    doi = "10.1103/PhysRevLett.69.2026",
    journal = "Phys. Rev. Lett.",
    volume = "69",
    pages = "2026--2029",
    year = "1992"
}

@article{Lewicki:2019gmv,
    author = "Lewicki, Marek and Vaskonen, Ville",
    title = "{On bubble collisions in strongly supercooled phase transitions}",
    eprint = "1912.00997",
    archivePrefix = "arXiv",
    primaryClass = "astro-ph.CO",
    reportNumber = "KCL-PH-TH/2019-88",
    doi = "10.1016/j.dark.2020.100672",
    journal = "Phys. Dark Univ.",
    volume = "30",
    pages = "100672",
    year = "2020"
}

@article{Lewicki:2020azd,
    author = "Lewicki, Marek and Vaskonen, Ville",
    title = "{Gravitational waves from colliding vacuum bubbles in gauge theories}",
    eprint = "2012.07826",
    archivePrefix = "arXiv",
    primaryClass = "astro-ph.CO",
    doi = "10.1140/epjc/s10052-021-09232-3",
    journal = "Eur. Phys. J. C",
    volume = "81",
    number = "5",
    pages = "437",
    year = "2021",
    note = "[Erratum: Eur.Phys.J.C 81, 1077 (2021)]"
}

@article{Lewicki:2020jiv,
    author = "Lewicki, Marek and Vaskonen, Ville",
    title = "{Gravitational wave spectra from strongly supercooled phase transitions}",
    eprint = "2007.04967",
    archivePrefix = "arXiv",
    primaryClass = "astro-ph.CO",
    reportNumber = "KCL-PH-TH/2020-36",
    doi = "10.1140/epjc/s10052-020-08589-1",
    journal = "Eur. Phys. J. C",
    volume = "80",
    number = "11",
    pages = "1003",
    year = "2020"
}

@article{Lewicki:2021xku,
    author = "Lewicki, Marek and Pujol{\`a}s, Oriol and Vaskonen, Ville",
    title = "{Escape from supercooling with or without bubbles: gravitational wave signatures}",
    eprint = "2106.09706",
    archivePrefix = "arXiv",
    primaryClass = "astro-ph.CO",
    doi = "10.1140/epjc/s10052-021-09669-6",
    journal = "Eur. Phys. J. C",
    volume = "81",
    number = "9",
    pages = "857",
    year = "2021"
}

@article{Lewicki:2022pdb,
    author = "Lewicki, Marek and Vaskonen, Ville",
    title = "{Gravitational waves from bubble collisions and fluid motion in strongly supercooled phase transitions}",
    eprint = "2208.11697",
    archivePrefix = "arXiv",
    primaryClass = "astro-ph.CO",
    doi = "10.1140/epjc/s10052-023-11241-3",
    journal = "Eur. Phys. J. C",
    volume = "83",
    number = "2",
    pages = "109",
    year = "2023"
}

@article{Lewicki:2023ioy,
    author = "Lewicki, Marek and Toczek, Piotr and Vaskonen, Ville",
    title = "{Primordial black holes from strong first-order phase transitions}",
    eprint = "2305.04924",
    archivePrefix = "arXiv",
    primaryClass = "astro-ph.CO",
    doi = "10.1007/JHEP09(2023)092",
    journal = "JHEP",
    volume = "09",
    pages = "092",
    year = "2023"
}

@article{Lewicki:2024ghw,
    author = "Lewicki, Marek and Toczek, Piotr and Vaskonen, Ville",
    title = "{Black Holes and Gravitational Waves from Slow First-Order Phase Transitions}",
    eprint = "2402.04158",
    archivePrefix = "arXiv",
    primaryClass = "astro-ph.CO",
    doi = "10.1103/PhysRevLett.133.221003",
    journal = "Phys. Rev. Lett.",
    volume = "133",
    number = "22",
    pages = "221003",
    year = "2024"
}

@article{Marzo:2018nov,
    author = "Marzo, Carlo and Marzola, Luca and Vaskonen, Ville",
    title = "{Phase transition and vacuum stability in the classically conformal B{\textendash}L model}",
    eprint = "1811.11169",
    archivePrefix = "arXiv",
    primaryClass = "hep-ph",
    reportNumber = "KCL-PH-TH/2018-68",
    doi = "10.1140/epjc/s10052-019-7076-x",
    journal = "Eur. Phys. J. C",
    volume = "79",
    number = "7",
    pages = "601",
    year = "2019"
}

@article{Profumo:2026dek,
    author = "Profumo, Stefano",
    title = "{Primordial black hole dark matter: A quantitative parameter sensitivity comparison across formation mechanisms and particle candidates}",
    eprint = "2606.12775",
    archivePrefix = "arXiv",
    primaryClass = "hep-ph",
    doi = "10.1103/nk1q-5k51",
    journal = "Phys. Rev. D",
    volume = "114",
    number = "6",
    pages = "063025",
    year = "2026"
}

@article{Weir:2017wfa,
    author = "Weir, David J.",
    title = "{Gravitational waves from a first order electroweak phase transition: a brief review}",
    eprint = "1705.01783",
    archivePrefix = "arXiv",
    primaryClass = "hep-ph",
    reportNumber = "HIP-2017-06-TH, HIP-2017-06/TH",
    doi = "10.1098/rsta.2017.0126",
    journal = "Phil. Trans. Roy. Soc. Lond. A",
    volume = "376",
    number = "2114",
    pages = "20170126",
    year = "2018",
    note = "[Erratum: Phil.Trans.Roy.Soc.Lond.A 381, 20230212 (2023)]"
}

@article{Witten:1984rs,
    author = "Witten, Edward",
    title = "{Cosmic Separation of Phases}",
    reportNumber = "PRINT-84-0400 (IAS,PRINCETON)",
    doi = "10.1103/PhysRevD.30.272",
    journal = "Phys. Rev. D",
    volume = "30",
    pages = "272--285",
    year = "1984"
}

@article{deCarlos:1993rbr,
    author = "de Carlos, B. and Casas, J. A.",
    title = "{One loop analysis of the electroweak breaking in supersymmetric models and the fine tuning problem}",
    eprint = "hep-ph/9303291",
    archivePrefix = "arXiv",
    reportNumber = "CERN-TH-6835-93, IEM-FT-70-93",
    doi = "10.1016/0370-2693(93)90940-J",
    journal = "Phys. Lett. B",
    volume = "309",
    pages = "320--328",
    year = "1993"
}

@article{tHooft:1979rat,
    author = "'t Hooft, Gerard",
    editor = "'t Hooft, Gerard and Itzykson, C. and Jaffe, A. and Lehmann, H. and Mitter, P. K. and Singer, I. M. and Stora, R.",
    title = "{Naturalness, chiral symmetry, and spontaneous chiral symmetry breaking}",
    reportNumber = "PRINT-80-0083 (UTRECHT)",
    doi = "10.1007/978-1-4684-7571-5_9",
    journal = "NATO Sci. Ser. B",
    volume = "59",
    pages = "135--157",
    year = "1980"
}

@article{Gould:2026rqz,
    author = "Gould, Oliver and Rassouli, Farbod-Sayyed and Saffin, Paul M.",
    title = "{Effective field theory for strong phase transitions}",
    eprint = "2610.10692",
    archivePrefix = "arXiv",
    primaryClass = "hep-ph",
    month = "10",
    year = "2026"
}

@article{Biondini:2026uds,
    author = "Biondini, Simone and Schicho, Philipp",
    title = "{A critical look at low-scale cosmological phase transitions in the PTA era}",
    eprint = "2607.02505",
    archivePrefix = "arXiv",
    primaryClass = "hep-ph",
    month = "7",
    year = "2026"
}

@article{Navarrete:2025yxy,
    author = {Navarrete, Pablo and Paatelainen, Risto and Sepp{\"a}nen, Kaapo and Tenkanen, Tuomas V. I.},
    title = "{Cosmological phase transitions without high-temperature expansions}",
    eprint = "2507.07014",
    archivePrefix = "arXiv",
    primaryClass = "hep-ph",
    reportNumber = "HIP-2025-20/TH",
    doi = "10.1007/JHEP01(2026)113",
    journal = "JHEP",
    volume = "01",
    pages = "113",
    year = "2026"
}

@article{Robson:2018ifk,
    author = "Robson, Travis and Cornish, Neil J. and Liu, Chang",
    title = "{The construction and use of LISA sensitivity curves}",
    eprint = "1803.01944",
    archivePrefix = "arXiv",
    primaryClass = "astro-ph.HE",
    doi = "10.1088/1361-6382/ab1101",
    journal = "Class. Quant. Grav.",
    volume = "36",
    number = "10",
    pages = "105011",
    year = "2019"
}

@article{Craig:2020jfv,
    author = "Craig, Nathaniel and Levi, Noam and Mariotti, Alberto and Redigolo, Diego",
    title = "{Ripples in Spacetime from Broken Supersymmetry}",
    eprint = "2011.13949",
    archivePrefix = "arXiv",
    primaryClass = "hep-ph",
    doi = "10.1007/JHEP02(2021)184",
    journal = "JHEP",
    volume = "02",
    pages = "184",
    year = "2021"
}

@article{Bringmann:2023iuz,
    author = "Bringmann, Torsten and Gonzalo, Tom{\'a}s E. and Kahlhoefer, Felix and Matuszak, Jonas and Tasillo, Carlo",
    title = "{Hunting WIMPs with LISA: correlating dark matter and gravitational wave signals}",
    eprint = "2311.06346",
    archivePrefix = "arXiv",
    primaryClass = "astro-ph.CO",
    doi = "10.1088/1475-7516/2024/05/065",
    journal = "JCAP",
    volume = "05",
    pages = "065",
    year = "2024"
}

@article{Lewicki:2024xan,
    author = "Lewicki, Marek and Merchand, Marco and Sagunski, Laura and Schicho, Philipp and Schmitt, Daniel",
    title = "{Impact of theoretical uncertainties on model parameter reconstruction from GW signals sourced by cosmological phase transitions}",
    eprint = "2403.03769",
    archivePrefix = "arXiv",
    primaryClass = "hep-ph",
    doi = "10.1103/PhysRevD.110.023538",
    journal = "Phys. Rev. D",
    volume = "110",
    number = "2",
    pages = "023538",
    year = "2024"
}

@article{Ai:2023see,
    author = "Ai, Wen-Yuan and Laurent, Benoit and van de Vis, Jorinde",
    title = "{Model-independent bubble wall velocities in local thermal equilibrium}",
    eprint = "2303.10171",
    archivePrefix = "arXiv",
    primaryClass = "astro-ph.CO",
    reportNumber = "KCL-PH-TH/2023-19",
    doi = "10.1088/1475-7516/2023/07/002",
    journal = "JCAP",
    volume = "07",
    pages = "002",
    year = "2023"
}

@article{Bodeker:2017cim,
    author = "Bodeker, Dietrich and Moore, Guy D.",
    title = "{Electroweak Bubble Wall Speed Limit}",
    eprint = "1703.08215",
    archivePrefix = "arXiv",
    primaryClass = "hep-ph",
    doi = "10.1088/1475-7516/2017/05/025",
    journal = "JCAP",
    volume = "05",
    pages = "025",
    year = "2017"
}

@article{Ekstedt:2024fyq,
    author = "Ekstedt, Andreas and Gould, Oliver and Hirvonen, Joonas and Laurent, Benoit and Niemi, Lauri and Schicho, Philipp and van de Vis, Jorinde",
    title = "{How fast does the WallGo? A package for computing wall velocities in first-order phase transitions}",
    eprint = "2411.04970",
    archivePrefix = "arXiv",
    primaryClass = "hep-ph",
    reportNumber = "CERN-TH-2024-174, DESY-24-162, HIP-2024-21/TH",
    doi = "10.1007/JHEP04(2025)101",
    journal = "JHEP",
    volume = "04",
    pages = "101",
    year = "2025"
}

@article{Bodeker:2009qy,
    author = "Bodeker, Dietrich and Moore, Guy D.",
    title = "{Can electroweak bubble walls run away?}",
    eprint = "0903.4099",
    archivePrefix = "arXiv",
    primaryClass = "hep-ph",
    doi = "10.1088/1475-7516/2009/05/009",
    journal = "JCAP",
    volume = "05",
    pages = "009",
    year = "2009"
}

@article{Klose:2026pux,
    author = "Klose, Philipp",
    title = "{Thermal Resummation for Very Strong First-order Phase Transitions}",
    eprint = "2607.21252",
    archivePrefix = "arXiv",
    primaryClass = "hep-ph",
    month = "7",
    year = "2026"
}

@article{Banik:2026ljf,
    author = "Banik, Amitayus and Kainulainen, Kimmo",
    title = "{Consistent Thermal Resummation and Phase Transitions with 2PI Methods}",
    eprint = "2608.04102",
    archivePrefix = "arXiv",
    primaryClass = "hep-ph",
    month = "8",
    year = "2026"
}

@article{Berthiaume:2026dkt,
    author = {Berthiaume, Rapha{\"e}l and Curtin, David and Luke, Michael and Rasovic, Andrija and Roy, Jyotirmoy},
    title = "{Hybrid Partial Dressing: Correct Effective Potentials at All Temperatures}",
    eprint = "2609.30366",
    archivePrefix = "arXiv",
    primaryClass = "hep-ph",
    month = "9",
    year = "2026"
}

@article{Zhao:2026tob,
    author = "Zhao, Yu-Bo and Li, Ji-Wei and Wang, Zhi-Wei",
    title = "{Thermal Resummation Effects on Electroweak Phase Transitions and Gravitational Waves in Conformal and Non-Conformal 2HDMs}",
    eprint = "2611.26417",
    archivePrefix = "arXiv",
    primaryClass = "hep-ph",
    month = "11",
    year = "2026"
}

@article{Li:2026fuy,
    author = "Li, Ji-Wei and Wang, Zhi-Wei and Zhao, Yu-Bo",
    title = "{Consistent Multi-Field Thermal Resummation I: From Partial Dressing to Two-Loop CJT}",
    eprint = "2612.21663",
    archivePrefix = "arXiv",
    primaryClass = "hep-ph",
    month = "12",
    year = "2026"
}

@article{Laine:2015kra,
    author = "Laine, M. and Meyer, M.",
    title = "{Standard Model thermodynamics across the electroweak crossover}",
    eprint = "1503.04935",
    archivePrefix = "arXiv",
    primaryClass = "hep-ph",
    doi = "10.1088/1475-7516/2015/07/035",
    journal = "JCAP",
    volume = "07",
    pages = "035",
    year = "2015"
}

@article{Escudero:2025kej,
    author = "Escudero, M. and Jackson, G. and Laine, M. and Sandner, S.",
    title = "{Fast and flexible neutrino decoupling. Part I. The~Standard~Model}",
    eprint = "2511.04747",
    archivePrefix = "arXiv",
    primaryClass = "hep-ph",
    reportNumber = "LA-UR-25-30442, CERN-TH-2025-225",
    doi = "10.1088/1475-7516/2026/02/046",
    journal = "JCAP",
    volume = "02",
    pages = "046",
    year = "2026"
}

@article{Jinno:2022mie,
    author = "Jinno, Ryusuke and Konstandin, Thomas and Rubira, Henrique and Stomberg, Isak",
    title = "{Higgsless simulations of cosmological phase transitions and gravitational waves}",
    eprint = "2209.04369",
    archivePrefix = "arXiv",
    primaryClass = "astro-ph.CO",
    reportNumber = "DESY 22-148, IFT-UAM/CSIC-22-100, TUM-HEP-1416/22",
    doi = "10.1088/1475-7516/2023/02/011",
    journal = "JCAP",
    volume = "02",
    pages = "011",
    year = "2023"
}

@article{Lofgren:2023sep,
    author = {L{\"o}fgren, Johan},
    title = "{Stop comparing resummation methods}",
    eprint = "2301.05197",
    archivePrefix = "arXiv",
    primaryClass = "hep-ph",
    doi = "10.1088/1361-6471/ad074b",
    journal = "J. Phys. G",
    volume = "50",
    number = "12",
    pages = "125008",
    year = "2023"
}

@article{Matuszak:2026xsz,
    author = "Matuszak, Jonas and Tasillo, Carlo",
    title = "{TransitionListener v2.0 -- Robust gravitational wave predictions for cosmological phase transitions}",
    eprint = "2605.15259",
    archivePrefix = "arXiv",
    primaryClass = "hep-ph",
    month = "5",
    year = "2026"
}

@article{Lofgren:2021ogg,
    author = {L{\"o}fgren, Johan and Ramsey-Musolf, Michael J. and Schicho, Philipp and Tenkanen, Tuomas V. I.},
    title = "{Nucleation at Finite Temperature: A Gauge-Invariant Perturbative Framework}",
    eprint = "2112.05472",
    archivePrefix = "arXiv",
    primaryClass = "hep-ph",
    reportNumber = "ACFI-T21-15, HIP-2021-44/TH, NORDITA 2021-110",
    doi = "10.1103/PhysRevLett.130.251801",
    journal = "Phys. Rev. Lett.",
    volume = "130",
    number = "25",
    pages = "251801",
    year = "2023"
}

@article{Bernardo:2026tki,
    author = "Bernardo, Fabio and Kierkla, Maciej and Leister, Nicholas and Schicho, Philipp and Schwaller, Pedro",
    title = "{Bubble nucleation with thermal higher-dimensional operators}",
    eprint = "2610.12284",
    archivePrefix = "arXiv",
    primaryClass = "hep-ph",
    reportNumber = "MITP-26-053",
    month = "10",
    year = "2026"
}

@article{Gelfand:1959nq,
    author = "Gelfand, I. M. and Yaglom, A. M.",
    title = "{Integration in functional spaces and its applications in quantum physics}",
    doi = "10.1063/1.1703636",
    journal = "J. Math. Phys.",
    volume = "1",
    pages = "48",
    year = "1960"
}

@article{Collins:2016aya,
    author = "Collins, John C. and Vermaseren, J. A. M.",
    title = "{Axodraw Version 2}",
    eprint = "1606.01177",
    archivePrefix = "arXiv",
    primaryClass = "cs.OH",
    month = "5",
    year = "2016"
}

@article{Kierkla:2025qyz,
    author = "Kierkla, Maciej and Schicho, Philipp and Swiezewska, Bogumila and Tenkanen, Tuomas V. I. and van de Vis, Jorinde",
    title = "{Finite-temperature bubble nucleation with shifting scale hierarchies}",
    eprint = "2503.13597",
    archivePrefix = "arXiv",
    primaryClass = "hep-ph",
    reportNumber = "CERN-TH-2025-046, HIP-2024-27/TH",
    doi = "10.1007/JHEP07(2025)153",
    journal = "JHEP",
    volume = "07",
    pages = "153",
    year = "2025"
}

@article{Langer:1969bc,
    author = "Langer, J. S.",
    title = "{Statistical theory of the decay of metastable states}",
    doi = "10.1016/0003-4916(69)90153-5",
    journal = "Annals Phys.",
    volume = "54",
    pages = "258--275",
    year = "1969"
}

@article{Callan:1977pt,
    author = "Callan, Jr., Curtis G. and Coleman, Sidney R.",
    title = "{The Fate of the False Vacuum. 2. First Quantum Corrections}",
    reportNumber = "HUTP-77-A032",
    doi = "10.1103/PhysRevD.16.1762",
    journal = "Phys. Rev. D",
    volume = "16",
    pages = "1762--1768",
    year = "1977"
}

@article{Linde:1980tt,
    author = "Linde, Andrei D.",
    title = "{Fate of the False Vacuum at Finite Temperature: Theory and Applications}",
    reportNumber = "LEBEDEV-80-92",
    doi = "10.1016/0370-2693(81)90281-1",
    journal = "Phys. Lett. B",
    volume = "100",
    pages = "37--40",
    year = "1981"
}

@article{Ekstedt:2023sqc,
    author = "Ekstedt, Andreas and Gould, Oliver and Hirvonen, Joonas",
    title = "{BubbleDet: a Python package to compute functional determinants for bubble nucleation}",
    eprint = "2308.15652",
    archivePrefix = "arXiv",
    primaryClass = "hep-ph",
    doi = "10.1007/JHEP12(2023)056",
    journal = "JHEP",
    volume = "12",
    pages = "056",
    year = "2023"
}

@article{Berera:2019uyp,
    author = {Berera, Arjun and Mabillard, Jo{\"e}l and Mintz, Bruno W. and Ramos, Rudnei O.},
    title = "{Formulating the Kramers problem in field theory}",
    eprint = "1906.08684",
    archivePrefix = "arXiv",
    primaryClass = "hep-ph",
    doi = "10.1103/PhysRevD.100.076005",
    journal = "Phys. Rev. D",
    volume = "100",
    number = "7",
    pages = "076005",
    year = "2019"
}

@article{Affleck:1980ac,
    author = "Affleck, Ian",
    title = "{Quantum Statistical Metastability}",
    reportNumber = "HUTP-80/A062",
    doi = "10.1103/PhysRevLett.46.388",
    journal = "Phys. Rev. Lett.",
    volume = "46",
    pages = "388",
    year = "1981"
}

@article{Hanggi:1990zz,
    author = "Hanggi, Peter and Talkner, Peter and Borkovec, Michal",
    title = "{Reaction-Rate Theory: Fifty Years After Kramers}",
    doi = "10.1103/RevModPhys.62.251",
    journal = "Rev. Mod. Phys.",
    volume = "62",
    pages = "251--341",
    year = "1990"
}

@article{Turner:1992tz,
    author = "Turner, Michael S. and Weinberg, Erick J. and Widrow, Lawrence M.",
    title = "{Bubble nucleation in first order inflation and other cosmological phase transitions}",
    reportNumber = "FERMILAB-PUB-91-334-A, CU-TP-558, IASSNS-HEP-92-21",
    doi = "10.1103/PhysRevD.46.2384",
    journal = "Phys. Rev. D",
    volume = "46",
    pages = "2384--2403",
    year = "1992"
}

@article{Ekstedt:2022tqk,
    author = "Ekstedt, Andreas",
    title = "{Bubble nucleation to all orders}",
    eprint = "2201.07331",
    archivePrefix = "arXiv",
    primaryClass = "hep-ph",
    reportNumber = "DESY-22-007",
    doi = "10.1007/JHEP08(2022)115",
    journal = "JHEP",
    volume = "08",
    pages = "115",
    year = "2022"
}

@article{Hirvonen:2022jba,
    author = "Hirvonen, J.",
    title = "{Intuitive method for constructing effective field theories}",
    eprint = "2205.02687",
    archivePrefix = "arXiv",
    primaryClass = "hep-ph",
    reportNumber = "HIP-2022-6/TH",
    month = "5",
    year = "2022"
}

@article{Baratella:2025dum,
    author = "Baratella, Pietro and Nemev{\v{s}}ek, Miha and Shoji, Yutaro and Trailovi{\'c}, Katarina and Ubaldi, Lorenzo",
    title = "{Functional determinants for false vacuum decay}",
    eprint = "2502.15878",
    archivePrefix = "arXiv",
    primaryClass = "hep-ph",
    doi = "10.1007/JHEP05(2025)100",
    journal = "JHEP",
    volume = "05",
    pages = "100",
    year = "2025"
}

@article{Andreassen:2017rzq,
    author = "Andreassen, Anders and Frost, William and Schwartz, Matthew D.",
    title = "{Scale Invariant Instantons and the Complete Lifetime of the Standard Model}",
    eprint = "1707.08124",
    archivePrefix = "arXiv",
    primaryClass = "hep-ph",
    doi = "10.1103/PhysRevD.97.056006",
    journal = "Phys. Rev. D",
    volume = "97",
    number = "5",
    pages = "056006",
    year = "2018"
}

@article{Bhattacharya:2024chz,
    author = "Bhattacharya, Arindam and Cotler, Jordan and Dersy, Aur{\'e}lien and Schwartz, Matthew D.",
    title = "{Collective coordinate fix in the path integral}",
    eprint = "2402.18633",
    archivePrefix = "arXiv",
    primaryClass = "hep-th",
    doi = "10.1103/PhysRevD.110.116023",
    journal = "Phys. Rev. D",
    volume = "110",
    number = "11",
    pages = "116023",
    year = "2024"
}

@phdthesis{Andreassen:2018ghv,
    author = "Andreassen, Anders Johan",
    title = "{Precision Tunneling Rate Calculations in Quantum Field Theory and the Ultimate Fate of Our Universe}",
    school = "Harvard U.",
    month = "3",
    year = "2018"
}

@article{Baacke:1999sc,
    author = "Baacke, Jurgen and Heitmann, Katrin",
    title = "{Gauge invariance of the one loop effective action of the Higgs field in the SU(2) Higgs model}",
    eprint = "hep-th/9905201",
    archivePrefix = "arXiv",
    reportNumber = "DO-TH-99-05A, DO-TH-99-08",
    doi = "10.1103/PhysRevD.60.105037",
    journal = "Phys. Rev. D",
    volume = "60",
    pages = "105037",
    year = "1999"
}

@article{Endo:2017tsz,
    author = "Endo, Motoi and Moroi, Takeo and Nojiri, Mihoko M. and Shoji, Yutaro",
    title = "{False Vacuum Decay in Gauge Theory}",
    eprint = "1704.03492",
    archivePrefix = "arXiv",
    primaryClass = "hep-ph",
    reportNumber = "KEK-TH-1971, UT-17-10",
    doi = "10.1007/JHEP11(2017)074",
    journal = "JHEP",
    volume = "11",
    pages = "074",
    year = "2017"
}

@article{Forman:1987gha,
    author = "Forman, Robin",
    title = "{Functional determinants and geometry}",
    doi = "10.1007/BF01391828",
    journal = "Invent. Math.",
    volume = "88",
    number = "3",
    pages = "447--493",
    year = "1987"
}

@article{Dunne:2006ct,
    author = "Dunne, Gerald V. and Kirsten, Klaus",
    title = "{Functional determinants for radial operators}",
    eprint = "hep-th/0607066",
    archivePrefix = "arXiv",
    doi = "10.1088/0305-4470/39/38/017",
    journal = "J. Phys. A",
    volume = "39",
    pages = "11915--11928",
    year = "2006"
}

@article{Laine:2017hdk,
    author = "Laine, M. and Meyer, M. and Nardini, G.",
    title = "{Thermal phase transition with full 2-loop effective potential}",
    eprint = "1702.07479",
    archivePrefix = "arXiv",
    primaryClass = "hep-ph",
    doi = "10.1016/j.nuclphysb.2017.04.023",
    journal = "Nucl. Phys. B",
    volume = "920",
    pages = "565--600",
    year = "2017"
}

@article{Levi:2022bzt,
    author = "Levi, Noam and Opferkuch, Toby and Redigolo, Diego",
    title = "{The supercooling window at weak and strong coupling}",
    eprint = "2212.08085",
    archivePrefix = "arXiv",
    primaryClass = "hep-ph",
    doi = "10.1007/JHEP02(2023)125",
    journal = "JHEP",
    volume = "02",
    pages = "125",
    year = "2023"
}

@article{Cornish:2017vip,
    author = "Cornish, Neil and Robson, Travis",
    editor = "Giardini, Domencio and Jetzer, Philippe",
    title = "{Galactic binary science with the new LISA design}",
    eprint = "1703.09858",
    archivePrefix = "arXiv",
    primaryClass = "astro-ph.IM",
    doi = "10.1088/1742-6596/840/1/012024",
    journal = "J. Phys. Conf. Ser.",
    volume = "840",
    number = "1",
    pages = "012024",
    year = "2017"
}

@article{Babak:2023lro,
    author = "Babak, Stanislav and Caprini, Chiara and Figueroa, Daniel G. and Karnesis, Nikolaos and Marcoccia, Paolo and Nardini, Germano and Pieroni, Mauro and Ricciardone, Angelo and Sesana, Alberto and Torrado, Jes{\'u}s",
    title = "{Stochastic gravitational wave background from stellar origin binary black holes in LISA}",
    eprint = "2304.06368",
    archivePrefix = "arXiv",
    primaryClass = "astro-ph.CO",
    doi = "10.1088/1475-7516/2023/08/034",
    journal = "JCAP",
    volume = "08",
    pages = "034",
    year = "2023"
}

@article{Lewicki:2021kmu,
    author = "Lewicki, Marek and Vaskonen, Ville",
    title = "{Impact of LIGO-Virgo black hole binaries on gravitational wave background searches}",
    eprint = "2111.05847",
    archivePrefix = "arXiv",
    primaryClass = "astro-ph.CO",
    doi = "10.1140/epjc/s10052-023-11323-2",
    journal = "Eur. Phys. J. C",
    volume = "83",
    number = "2",
    pages = "168",
    year = "2023"
}

@article{Pieroni:2020rob,
    author = "Pieroni, Mauro and Barausse, Enrico",
    title = "{Foreground cleaning and template-free stochastic background extraction for LISA}",
    eprint = "2004.01135",
    archivePrefix = "arXiv",
    primaryClass = "astro-ph.CO",
    doi = "10.1088/1475-7516/2020/07/021",
    journal = "JCAP",
    volume = "07",
    pages = "021",
    year = "2020",
    note = "[Erratum: JCAP 09, E01 (2020)]"
}

@article{Boileau:2021sni,
    author = "Boileau, Guillaume and Lamberts, Astrid and Christensen, Nelson and Cornish, Neil J. and Meyer, Renate",
    title = "{Spectral separation of the stochastic gravitational-wave background for LISA in the context of a modulated Galactic foreground}",
    eprint = "2105.04283",
    archivePrefix = "arXiv",
    primaryClass = "gr-qc",
    doi = "10.1093/mnras/stab2575",
    journal = "Mon. Not. Roy. Astron. Soc.",
    volume = "508",
    number = "1",
    pages = "803--826",
    year = "2021",
    note = "[Erratum: Mon.Not.Roy.Astron.Soc. 508, 5554--5555 (2021)]"
}

@article{Hindmarsh:2024ttn,
    author = "Hindmarsh, Mark and Hooper, Deanna C. and Minkkinen, Tiina and Weir, David J.",
    title = "{Recovering a phase transition signal in simulated LISA data with a modulated galactic foreground}",
    eprint = "2406.04894",
    archivePrefix = "arXiv",
    primaryClass = "astro-ph.CO",
    reportNumber = "HIP-2024-8/TH",
    doi = "10.1088/1475-7516/2025/04/052",
    journal = "JCAP",
    volume = "04",
    pages = "052",
    year = "2025"
}

@misc{cosmogw,
    author = "Roper Pol, Alberto",
    title = "{CosmoGW}",
    howpublished = "\url{https://github.com/cosmoGW/cosmoGW}"
}

@inproceedings{Stomberg:2025kxf,
    author = "Stomberg, Isak and Roper Pol, Alberto",
    title = "{Gravitational wave spectra for cosmological phase transitions with non-linear decay of the fluid motion}",
    booktitle = "{59th Rencontres de Moriond on Gravitation}: {Moriond 2025 Gravitation}",
    eprint = "2508.04263",
    archivePrefix = "arXiv",
    primaryClass = "gr-qc",
    month = "8",
    year = "2025"
}

@article{Ihrig:2019kfv,
    author = "Ihrig, Bernhard and Zerf, Nikolai and Marquard, Peter and Herbut, Igor F. and Scherer, Michael M.",
    title = "{Abelian Higgs model at four loops, fixed-point collision and deconfined criticality}",
    eprint = "1907.08140",
    archivePrefix = "arXiv",
    primaryClass = "cond-mat.str-el",
    reportNumber = "HU-EP-19/19, DESY-19-124, DESY 19-124, SAGEX-19-16",
    doi = "10.1103/PhysRevB.100.134507",
    journal = "Phys. Rev. B",
    volume = "100",
    number = "13",
    pages = "134507",
    year = "2019"
}

@article{Escriva:2019phb,
    author = "Escriv\`a, Albert and Germani, Cristiano and Sheth, Ravi K.",
    title = "{Universal threshold for primordial black hole formation}",
    eprint = "1907.13311",
    archivePrefix = "arXiv",
    primaryClass = "gr-qc",
    doi = "10.1103/PhysRevD.101.044022",
    journal = "Phys. Rev. D",
    volume = "101",
    number = "4",
    pages = "044022",
    year = "2020"
}

@article{Gould:2021oba,
    author = "Gould, Oliver and Tenkanen, Tuomas V. I.",
    title = "{On the perturbative expansion at high temperature and implications for cosmological phase transitions}",
    eprint = "2104.04399",
    archivePrefix = "arXiv",
    primaryClass = "hep-ph",
    reportNumber = "NORDITA 2021-010",
    doi = "10.1007/JHEP06(2021)069",
    journal = "JHEP",
    volume = "06",
    pages = "069",
    year = "2021"
}

@article{Kierkla:2026bnm,
    author = "Kierkla, Maciej and Lewicki, Marek and Schicho, Philipp and Schmitt, Daniel and Swiezewska, Bogumila",
    title = "{Theoretical uncertainties in reconstructing model parameters with gravitational waves from supercooled phase transitions}",
    eprint = "2607.18233",
    archivePrefix = "arXiv",
    primaryClass = "hep-ph",
    reportNumber = "KA-TP-17-2026",
    month = "7",
    year = "2026"
}
}

\end{document}